\documentclass[aps,prx,10pt,floatfix,twocolumn,amsmath,amssymb,superscriptaddress,nofootinbib,longbibliography]{revtex4-2}

\input{macros_arxiv.sty}
\hypersetup{colorlinks=true,citecolor=blue,linkcolor=blue,urlcolor=blue}

\begin{document}

\author{Jakob Hüpfl}

\affiliation{Institute for Theoretical Physics, Vienna University of Technology (TU Wien), Wiedner Hauptstra\ss e 8-10/136, A-1040 Vienna, Austria}
\author{Stefan Rotter}
\affiliation{Institute for Theoretical Physics, Vienna University of Technology (TU Wien), Wiedner Hauptstra\ss e 8-10/136, A-1040 Vienna, Austria}
\author{Benjamin A. Stickler}
\affiliation{Institute for Complex Quantum Systems and Center for Integrated Quantum Science and Technology, Ulm University, Albert-Einstein-Allee 11, D-89069 Ulm, Germany}

\title{The decoherence cost of optical forces}

\begin{abstract}
Light scattered from mechanical objects carries away momentum as well as information about their configuration. Both of these flows are encoded in the classical scattering matrix and its configuration derivatives: the momentum flow gives rise to the optical forces described by Maxwell's stress tensor, and the information flow limits how precisely the configuration can be measured. Here we show that the same scattering matrix also fully determines the Markovian quantum dynamics of lossless particles of arbitrary size and shape under coherent illumination. The resulting master equations reproduce the classical optical forces and torques and consistently describe shot-noise heating, decoherence, and the backaction of continuous detection. We prove that superpositions of mechanical configurations decohere at exactly half the rate at which the scattered light discriminates between them; for nearby configurations, this rate is set by the Fisher-information flux carried away by the scattered light. The link we establish between momentum and information flow yields fundamental tradeoffs between optical forces and decoherence, and a no-go theorem for decoherence-free optical trapping in free space. We demonstrate how structured environments, wavefront shaping, and system design circumvent or relax these limits, and how shaped light can channel information about the motion of a dielectric particle to a detector. Our results bring the tools of complex scattering and wavefront shaping to the quantum control of mechanical motion.
\end{abstract}

\maketitle

\begin{figure*}
    \centering
    \includegraphics[width=1\linewidth]{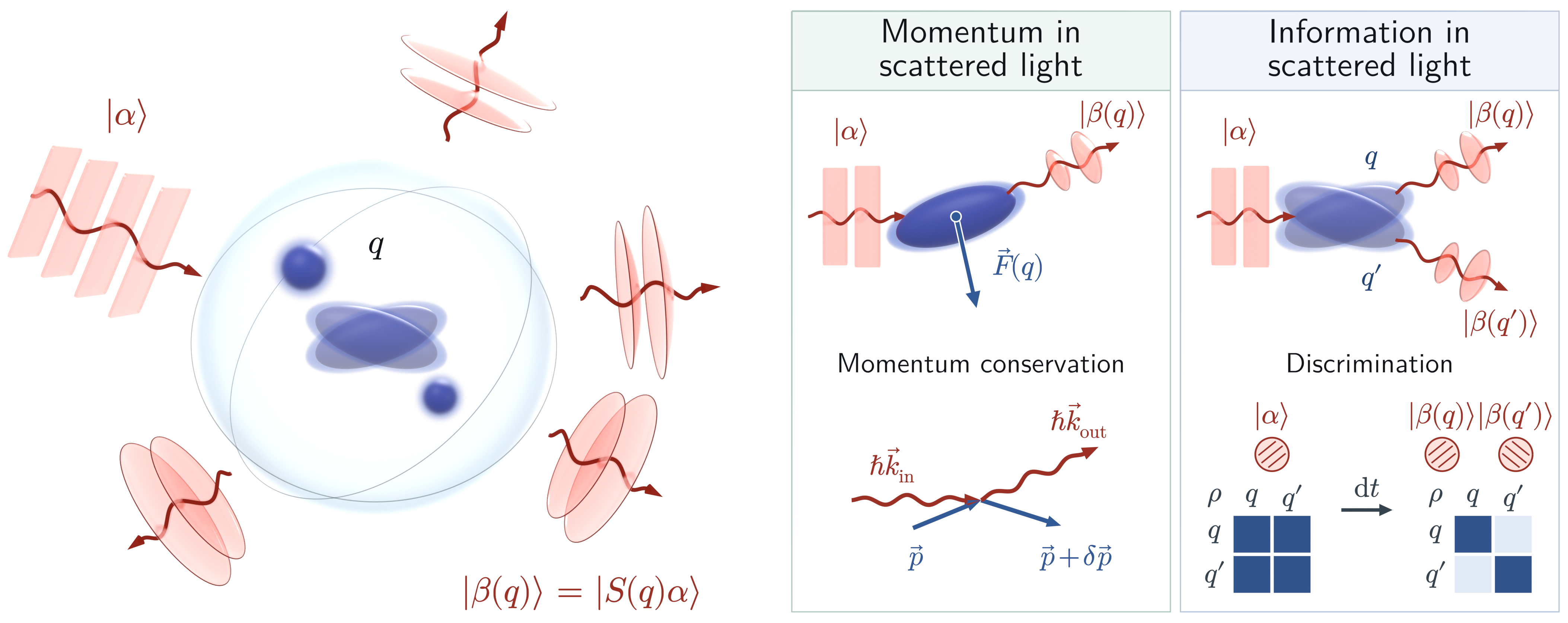}
    \caption{\textbf{Scattering picture of force and decoherence.} 
    An incident coherent field with mode amplitudes $\cinvec$ (red arrows) interacts with mechanical objects (blue, ellipses/circles) within a scattering region and emerges as an outgoing coherent field with configuration-dependent amplitudes $\coutvec(\confvec q)=\Smat(\confvec q)\cinvec$. The system configuration is parameterized by coordinates $q_m$ (here center-of-mass positions and orientations). The optical force $F_m(\confvec{q})$ (blue arrows) balances the change of momentum of the light (red arrows). The outgoing radiation carries information about the mechanical configuration. For a mechanical superposition of configurations $\confvec q$ and $\confvec q'$, the increasing distinguishability of mode amplitudes $\coutvec(\confvec{q})$ and $\coutvec(\confvec{q}')$ reduces the coherences (off-diagonal elements of $\oper{\rho}$), while populations (diagonal) are unchanged. This relation is expressed by a conservation law relating logarithmic mechanical coherence to the discrimination of the outgoing fields.}
    \label{fig:sketch}
\end{figure*}

\section{Introduction}

Ever since the seminal work by Arthur Ashkin \cite{PhysRevLett.24.156}, light has been used to achieve control over the mechanical motion of objects ranging in size from single atoms and molecules via nanomechanical systems to biological cells \cite{jones1945optical,gao2017optical,volpe2023roadmap}. Today, the ability to detect and control the dynamics of small objects with shaped light fields plays a central role in numerous cutting-edge research activities \cite{dholakia2007optical}. In these applications, light typically acts both as a carrier of information and as a mediator of momentum and both flows can be manipulated and detected using the tools of wavefront shaping and complex scattering \cite{rotter2017light,cao2022shaping,gigan2022roadmap,huepfl2024continuity,weimar2026controlling}. The central theoretical paradigm that underlies these feats in micromanipulation is Maxwell's stress tensor theorem \cite{jackson1999}, which expresses the momentum balance between electromagnetic fields and a quasistatic composition of mechanical objects. Its modern scattering formulation in terms of the generalized Wigner--Smith matrix \cite{PhysRevLett.119.033903,horodynski2020optimal,Hüpfl2023,Hüpfl2023b} provides a natural language to identify and engineer the light fields required for precisely manipulating collections of objects in complex scattering environments. Shaped light fields have, for instance, been used to correct aberrations in situ~\cite{cizmar2010insitu}, to optimize quadratic light--matter observables through optical eigenmodes~\cite{mazilu2011optical}, to maximize the stiffness of optical tweezers for a given photon budget~\cite{taylor2015enhanced,butaite2024photon}, and to enhance the trapping, cooling, and recoil-heating control of levitated nanoparticles~\cite{Hüpfl2023b,kleine2025wavefront,marot2026recoil}. The same scattering-matrix framework determines the Fisher information about a target that can be extracted from the scattered light~\cite{bouchet2021maximum,horodynski2021invariance,huepfl2024continuity,weimar2026controlling}, the optimal coherent states for deciding between two configurations of a target~\cite{PhysRevLett.127.253902}, and the optimal quantum states of light for micromanipulation and metrology~\cite{Rachbauer:24}. In all of these works, however, the target is a classical parameter of the scattering matrix; here, we treat it as a quantum degree of freedom.

Following early proposals~\cite{chang2010cavity,PhysRevA.83.013803,romero2010toward}, recent experiments with levitated nanoparticles \cite{delic2019,gieseler2012subkelvin,millen2020optomechanics,gonzalez2021,stickler2021quantum,rossi2026levitodynamics} in ultra-high vacuum have demonstrated that their center-of-mass and rotational motion can be controlled in the quantum regime \cite{delic2020cooling,magrini2021,tebbenjohanns2021,kamba2022,piotrowski2023simultaneous,dania2025high,troyer2026quantum}. Due to their extreme isolation from environmental perturbations, these systems provide a promising platform for precision sensing with potentially far-reaching implications for future acceleration, force, and torque sensors as well as for fundamental tests of quantum mechanics \cite{arndt2014testing,millen2020quantum,moore2021searching,carney2021mechanical}. From a conceptual point of view, preparing and controlling mechanical objects in the quantum regime requires balancing the flow of momentum with the detrimental impact of photon shot noise. Photon recoil heating has been measured directly~\cite{jain2016direct}, its statistics have been analyzed theoretically~\cite{seberson2020distribution}, and it is a limiting decoherence channel in current experiments, which has motivated its suppression with squeezed light~\cite{gonzalezballestero2023suppressing}, reflective boundaries~\cite{eschner2001light,hetet2010qed,weiser2025backaction,gajewski2025backaction}, cavity-modified emission~\cite{lednev2026engineering,gonzalezballestero2026opticalpotentialshapingphoton}, and wavefront shaping~\cite{marot2026recoil}. Low-decoherence optical potentials are also a key requirement for proposals to create large motional superpositions~\cite{romeroisart2011quantum,neumeier2024fast,rodallordes2024macroscopic}. 

The underlying mechanisms can be theoretically well understood in terms of Markovian quantum master equations \cite{breuer2002theory}. Such master equations have been derived for a dielectric of arbitrary shape in an optical cavity \cite{pflanzer2012master}, for the emission of thermal radiation \cite{schafer2024decoherence}, for single spherical \cite{PhysRevA.83.013803} and aspherical \cite{PhysRevA.94.033828,papendell2017quantum} nanoparticles, for particles near surfaces \cite{sinha2020quantum,jakubec2025decoherence}, for coherent scattering into optical cavities \cite{gonzalezballestero2019theory}, and for co-levitated nanoparticles \cite{PhysRevA.110.063507}. Related quantum descriptions of light scattering have been developed for a single Mie sphere \cite{maurer2023quantum, PhysRevA.108.033714,PhysRevLett.130.233601}. What these works leave open is how, in general, the optical forces on a quantum object are tied to the decoherence they entail, and which light fields control its motion at the lowest decoherence cost.

Here, we establish this connection. We show that for any number of lossless objects of arbitrary size and shape, the optical forces, the decoherence, and the measurement backaction all follow from the flux-normalized $\Smat$-matrix and its dependence on the mechanical configuration. This matrix is a classical quantity, which can nowadays be measured directly in optical experiments~\cite{popoff2010measuring,choi2013measurement,badon2016smart,rotter2017light,sui2026transmission}. Its variation with the configuration determines both sides of this connection: the derivative of the $\Smat$-matrix defines the generalized Wigner--Smith matrix~\cite{PhysRevLett.119.033903,horodynski2020optimal}, which yields the forces, while the difference of the $\Smat$-matrix between two configurations defines the discrimination matrix~\cite{PhysRevLett.127.253902}, which quantifies how well the scattered light tells them apart and yields the decoherence. For nearby configurations, the latter reduces to the Fisher-information matrix~\cite{bouchet2021maximum}. As we will show, the unitarity of the $\Smat$-matrix imposes a universal lower per photon bound on the decoherence that accompanies a given optical force, and wavefront shaping becomes a tool to reach it.

Three main aspects must be included in a description of light scattering from lossless mechanical objects in the quantum regime: first, the quantum nature of the electromagnetic fields implies shot-noise fluctuations, which randomly transfer momentum and energy to the mechanical objects; 
second, the scattered radiation carries away information about the mechanical configuration and thereby decoheres superpositions;
third, detection of the scattered radiation modifies the state of the mechanical objects, conditioning it on the measurement record. 
The master equations we derive from the $\Smat$-matrix consistently contain all of these aspects. We find that quantum superpositions of two mechanical configurations decohere at exactly half the rate at which the scattered light discriminates between them. 
This establishes a precise link between decoherence and the which-configuration-information imprinted onto the scattered fields \cite{joos1985emergence,gallis1990environmental,hornberger2003collisional,schlosshauer2019quantum}. For coherent illumination, this familiar overlap picture of scattering decoherence takes the form of an exact identity with the classical discrimination rate, and it generalizes earlier connections between recoil heating and the information radiation pattern for dipole \cite{tebbenjohanns2019optimal} and Mie \cite{PhysRevA.108.033714} scatterers to arbitrary lossless dielectrics. Based on these equations, we show how wavefront shaping can reduce decoherence and improve the collection of information by a detector.

The article is structured as follows: in Sec.~\ref{sec:mainresults} we present our main results by discussing the properties and implications of the derived light scattering master equations. In Sec.~\ref{sec:LSME} we derive the light-scattering master equation by combining the techniques of complex scattering with the concept of collision models for open quantum systems. In Sec.~\ref{sec:no_go}, we establish no-go theorems for decoherence-free trapping in free space. In Sec.~\ref{sec:no_go_supp}, we show how this limitation can be circumvented by engineering scattering environments. In Sec.~\ref{sec:decoh_supp}, we develop weak-coupling strategies for decoherence suppression through wavefront shaping and system design. In Sec.~\ref{sec:conclusion} we conclude and provide an outlook on future steps.

\section{Main results}
\label{sec:mainresults}

We consider a mechanical system with $d$ degrees of freedom $\confvec q=(q_1,\ldots,q_d)$, such as the center-of-mass position, orientation, and elastic deformation of several objects. This system is illuminated by  quasimonochromatic electromagnetic waves with carrier frequency $\omega = k c$, with the speed of light $c$, such that the physical electric field can be written as $\Efield(\threevec r,t)=\Re\left[\Efield_\omega(\threevec r,t)e^{-i\omega t}\right]$, where $\Efield_\omega(\threevec r,t)$ denotes the slowly varying complex envelope. 

We describe the interaction between light and mechanical objects in terms of the radiation entering and leaving a scattering region ${\cal R}$ (see Fig.~\ref{fig:sketch}), outside of which the electromagnetic field propagates in a fixed reference environment, such as free space or a waveguide. This representation allows us to characterize both the momentum transferred to the mechanical objects and the information about their configuration carried away by the scattered light.
Asymptotically far away from the scattering region, the envelope can then be expanded in the asymptotic solutions $\threevec{\mathcal{E}}_{\rm in/out,\mu}(\threevec r)$ of the free Maxwell equations with in- and out-going boundary conditions. The mode index $\mu$ labels all spatial modes for fixed frequency $\omega$, so that we can write
\begin{equation}
    \Efield_\omega(\threevec r,t)
    =\sum_\mu\left[\cin_\mu(t) \threevec{\mathcal{E}}_{{\rm in},\mu}(\threevec r)+\cout_\mu(t) \threevec{\mathcal{E}}_{{\rm out},\mu}(\threevec r)\right]
\end{equation}
for $\threevec r \in \partial \mathcal{R}$. 
The incoming channel coefficients quantify the incoming photon flux
\begin{align}
      \dot N_\text{in}(t)& = \sum_\mu |\cin_\mu(t)|^2 = \cinvec^\dagger\cinvec
\end{align}
which is related to the total power of the incoming field through $P_{\rm in}(t) = \hbar \omega \dot{N}_{\rm in}(t)$. Here, we collected all channel coefficients in infinite-dimensional channel tuples $[\cinvec]_\mu = \cin_\mu(t)$ and defined $\cinvec^\dagger$ as the row vector of complex conjugate channel coefficients. Similarly, the outgoing channel coefficients $\cout_\mu(t)$ are calculated using the outgoing fields $\threevec{\mathcal{E}}_{{\rm out},\mu}$ and are normalized to the outgoing photon flux $\dot{N}_{\rm out}(t) = \coutvec^\dagger \coutvec$.

In the relevant case that the mechanical system is composed of linear, passive, and lossless dielectric objects, the incident and outgoing amplitudes are related by a scattering matrix $\Smat$. Since the mechanical degrees of freedom move much slower than the timescale set by the light propagation, we can describe the scattering matrix in the {\it sudden approximation} as a function of the mechanical configuration $\confvec q$, i.e.,
\begin{equation}
    \coutvec(\confvec q,t)=\Smat(\confvec q)\cinvec(t).
    \label{eq:static_scattering_relation}
\end{equation}
Here, the scattering matrix is evaluated at the carrier frequency of the incident light, $\Smat(\confvec q)=\Smat(\confvec q,\omega)$, and therefore retains the full response of the scatterer at that frequency, including resonances. The sudden approximation only neglects the delay and distortion of the light envelope. This requires the duration of the scattering response, including the Wigner--Smith time delay given by the frequency derivative of $\Smat$~\cite{PhysRev.98.145,PhysRev.118.349}, to be short compared to both the envelope timescale and the timescales of mechanical motion.
The scattering matrix is unitary for each configuration $\Smat^\dagger(\confvec q) \Smat(\confvec q)=\mat{1}$, so that the incident and outgoing photon fluxes are equal. 
To distinguish scattering from unperturbed field propagation, we introduce the T-matrix as ${\Smat}(q) = \mat{1}+ i \mat{T}(q)$~\cite{Hornberger_2007}, where unitarity implies the optical theorem $\mat{T}^\dagger(q) \mat{T}(q) = - i [ \mat{T}(q) - \mat{T}^\dagger(q)]$.

We are now in a position to discuss the quantum master equation for the mechanical dynamics under the impact of electromagnetic radiation and mode-resolved continuous homodyne detection of the scattered light. This master equation represents the quantum counterpart of Maxwell's stress tensor theorem for lossless dielectric mechanical objects in the quantum regime. For homodyne detection, we can, without loss of generality, choose the outgoing-mode basis to coincide with the detection basis, such that each mode $\mu$ is monitored with detection efficiency $0\leq \eta_\mu \leq 1$ and local oscillator phases $\varphi_\mu$. The mechanical state is described by the density operator $\oper{\rho}_c$, where the subscript $c$ indicates the conditioning on the measurement record. Denoting the purely mechanical Hamiltonian by $\oper H_\text{s}$, we show in Sec.~\ref{sec:LSME} that the mechanical dynamics are described by the stochastic monitoring quantum master equation
\begin{equation}\label{eq:lightscatteringme}
    d\oper{\rho}_c =-\frac{i}{\hbar}[\oper H_\text{s},\oper{\rho}_c]dt + \lind[\oper{\rho}_c] dt + \sum_\mu\sqrt{\eta_\mu}\,\mathcal H_\mu[\oper{\rho}_c]\,dW_\mu,
\end{equation}
with independent Wiener increments $\mathbb{E}[d W_\mu(t)]=0$ and $\mathbb{E}[dW_\mu(t) dW_\nu(t)] = \delta_{\mu \nu} dt$, which account for the shot-noise fluctuations in the homodyne measurement records, where $\mathbb{E}$ is the expectation value over the measurement record. Here, the second term on the right hand side of Eq.~\eqref{eq:lightscatteringme} describes the interaction with electromagnetic radiation through a Lamb shift as well as through a Lindblad dissipator
\begin{equation}\label{eq:lindbladian}
    \lind[\oper{\rho}] = i\left [ \Re \left [\cinvec^\dagger \mat{T}(\oper{q})  \cinvec \right ],\oper{\rho}\right ] + \sum_\mu \left [ \oper{L}_\mu \oper{\rho} \oper{L}_\mu^\dagger - \frac{1}{2} \left \{\oper{L}_\mu^\dagger \oper{L}_\mu ,\oper{\rho}\right \} \right ] 
\end{equation}
with the Lindblad operators $\oper{L}_\mu = \left [\mat{T}(\oper{q}) \cinvec \right ]_\mu$. The dissipator has the same structure as the T-operator master equation derived in Ref.~\cite{pflanzer2012master} for a single dielectric in a cavity. Here, the entire generator, including the full optical force, is determined by the on-shell $\Smat$-matrix, which allows us to identify its coefficients with the generalized Wigner--Smith and Fisher-information matrices and to include mode-resolved homodyne detection. Note that T-operator master equations have also been discussed for particles in a thermal background gas \cite{hornberger2003collisional,Hornberger_2007,PhysRevA.94.033828}. The third term on the right hand side of  Eq.~\eqref{eq:lightscatteringme} describes the conditioning of the mechanical quantum state $\oper{\rho}_c$ on the measurement record 
through the nonlinear innovation superoperator
\begin{align}\label{eq:innovation}
    \mathcal H_\mu[\oper{\rho}_c]
    = & i e^{-i\varphi_\mu}\oper{L}_\mu\oper{\rho}_c
    -i e^{i\varphi_\mu}\oper{\rho}_c \oper{L}_\mu^\dagger \nonumber \\
    & -{\rm tr}\!\left[(i e^{-i\varphi_\mu}\oper{L}_\mu-i e^{i\varphi_\mu}\oper{L}_\mu^\dagger)\oper{\rho}_c\right]\oper{\rho}_c.
\end{align}
The corresponding measurement record in each mode $\mu$ is
\begin{equation}\label{eq:records}
    dr_\mu = \sqrt{\eta_\mu} {\rm tr} \left [ \left (i e^{-i\varphi_\mu}\oper{L}_\mu - i e^{i\varphi_\mu} \oper{L}^\dagger_\mu \right ) \oper{\rho}_c \right ]dt + dW_\mu,
\end{equation}
The unconditional part of the master equation \eqref{eq:lightscatteringme} can be derived, for instance, in a Born-Markov derivation tracing out the vacuum field \cite{pflanzer2012master}. Here, we instead use a collision model with temporally localized and independent optical wavepackets of coherent states, that enter and leave the scattering region on a timescale that is fast in comparison to the timescale of mechanical motion. The collision-model requires no assumptions on the size, shape, composition, or number of the mechanical objects beyond the condition that the scattering process is lossless, linear, fast compared to the mechanical motion, and only weakly dispersive over the bandwidth of the incident light.

In the following we will establish that the light-scattering master equation \eqref{eq:lightscatteringme} accounts for optical forces, scattering-induced decoherence, and measurement-induced backaction of the mechanical quantum system, thus consistently extending Maxwell's stress tensor theorem for lossless objects to the quantum regime. In addition, the master equation has a number of notable implications, that make it relevant for micromanipulation tasks of nanomechanical quantum systems:

The unconditional state $\oper{\rho} = \mathbb{E}(\oper{\rho}_c)$ follows the Lindblad quantum master equation $\partial_t \oper{\rho} = -i[\oper{H}_s,\oper{\rho}]/\hbar + \lind[\oper{\rho}]$. A straightforward calculation shows that then the generalized optical force transferred to the mechanical degree of freedom $\oper{q}_m$ with momentum conjugate $\oper{p}_m$ is consistently given by the expectation value of the classical optical force ${\rm tr} \left ( \oper p_m  \lind[\oper{\rho}] \right ) = \left\langle F_m(\oper{\confvec q})\right\rangle$, where ${\rm tr}(\cdot)$ denotes the operator trace so that $\langle \cdot \rangle = {\rm tr}(\cdot \oper{\rho})$ is the expectation value. The time-averaged generalized optical force acting on the degree of freedom $q_m$ agrees with the classical force that follows from the scattering formulation of Maxwell's stress tensor $F_m(\confvec q)=\hbar\cinvec^\dagger \GWS_m(\confvec q)\cinvec$ 
\cite{horodynski2020optimal,Hüpfl2023,Hüpfl2023b}, with $\partial_m = \partial/\partial q_m$, as expressed through the generalized Wigner--Smith (GWS) matrix \cite{PhysRevLett.119.033903,horodynski2020optimal} (parametric derivatives of this type were studied earlier in mesoscopic physics~\cite{Brouwer1997,Brouwer1999}).
\begin{equation}
    \GWS_m(\confvec q)=\partial_m \Re\left [ \mat{T}(q)\right] + \Im \left [ \mat{T}^\dagger(q) \partial_m \mat{T}(q) \right ].
    \label{eq:static_gws}
\end{equation}
Here, $\Re({\rm T}) = ({\rm T} + {\rm T}^\dagger)/2$ refer to the Hermitian and $i \Im({\rm T}) = ({\rm T} - {\rm T}^\dagger)/2$ to the anti-Hermitian part of the matrices. Comparison with the light-scattering master equation \eqref{eq:lindbladian} shows that the Lamb shift is equal to the conservative optical potential, whose force is given by the first term of Eq.~\eqref{eq:static_gws}, while the Lindblad dissipator contributes the remaining part of the optical force, including the non-conservative contributions, given by the second term in Eq.~\eqref{eq:static_gws}. 

The master equation also describes decoherence of the mechanical degrees of freedom. Specifically, the Lindblad operators are diagonal in the configuration space coordinates implying that the coherences between $|\confvec q\rangle$ and $|\confvec q'\rangle$ evolve as
\begin{equation}\label{eq:coherences}
    \langle \confvec q | \lind[\oper{\rho}] | \confvec q'\rangle
    =\left[i\dot{\Theta}(\confvec q,\confvec q',t)
    -\frac12\Gamma(\confvec q,\confvec q',t)\right]
    \langle \confvec q| \oper{\rho} |\confvec q'\rangle.
\end{equation}
Here, the first term on the right-hand side is the rate of change of the relative phase, called \emph{relative phase rate} in the following,
\begin{align}
    \dot{\Theta}(\confvec q,\confvec q',t)
    = &
    \cinvec^\dagger \Re\left[{\rm T}(\confvec q) - {\rm T}(\confvec q')\right ]\cinvec \nonumber \\
    & + \cinvec^\dagger \Im \left [ {\rm T}^\dagger(q'){\rm T}(\confvec q)\right ]\cinvec.
\end{align}
The second term on the right-hand side describes decoherence at half the \emph{discrimination rate}
\begin{equation}\label{eq:discriminationrate}
    \Gamma(q,q',t)= \cinvec^\dagger\Dmat(\confvec q,\confvec q')\cinvec,
\end{equation}
where the discrimination matrix, was first introduced in Ref.~\cite{PhysRevLett.127.253902} to identify the coherent input states that best discriminate between two configurations of a scattering target
\begin{equation}
    \Dmat(\confvec q,\confvec q')=\left[{\rm T}^\dagger(\confvec q)-{\rm T}^\dagger(\confvec q')\right]\left[{\rm T}\vphantom{^{\dagger}}(\confvec q)-{\rm T}(\confvec q')\right].
    \label{eq:static_discrimination_matrix}
\end{equation}
The discrimination rate quantifies how rapidly information carried away by the scattered light allows one to distinguish two mechanical configurations $\confvec q$ and $\confvec q'$: for coherent illumination, the scattered light enters the minimal (Helstrom) error probability of this binary decision only through the time-integrated discrimination rate~\cite{PhysRevLett.127.253902}. Equation~\eqref{eq:coherences} shows that the same classical quantity also sets the decoherence of the corresponding mechanical superposition. 

Equation~\eqref{eq:coherences} thus provides the basis for formulating a conservation law relating the loss of logarithmic mechanical coherence to the accumulation of distinguishability in the outgoing radiation, i.e. on timescales short compared to the mechanical motion $\partial_t [\ln|\bra{q}\oper{\rho}\ket{q'}| + \frac12 \int_{t_0}^t \Gamma(q,q',t') dt'] = 0$.

We thus found that the quantum master equation of a mechanical system under lossless electromagnetic scattering in the sudden (quasistatic) approximation is fully determined by the classical $\Smat$-matrix, so that the resulting optical forces follow from the generalized Wigner--Smith matrix and the decoherence rate is determined by the discrimination rate. While Maxwell's stress tensor theorem can be read as the momentum balance between mechanical system and electromagnetic field, its quantum version also accounts for the information carried away in the electromagnetic degrees of freedom and the resulting decoherence of the mechanical state. The fact that the scattered field transports both momentum and information has implications for micromanipulation: The coherence evolution \eqref{eq:coherences} implies that the optical forces and the ensuing decoherence cannot be tuned independently. For instance, the unitarity of the $\Smat$-matrix implies that the discrimination matrix fulfills ${\Dmat}^2(q,q') = 4 {\Dmat}(q,q') - 4 {\rm Im}[{\Smat}^\dagger(q'){\Smat}(q)]^2$. Since ${\Dmat}^2(q,q')$ is positive semidefinite and by using the Cauchy--Schwarz inequality we thus obtain that the discrimination rate is never smaller than the squared relative phase rate over the photon flux
\begin{equation}\label{eq:tradeoff}
    \Gamma(q,q',t) \geq \frac{\dot{\Theta}^2(q,q',t)}{\dot N_{\rm in}(t)},
\end{equation}
for all combinations of $q$ and $q'$. This relation implies tradeoff relations between optical forces acting on mechanical systems and the accompanied decoherence and perturbation through shot noise, which set limits to the ability of optical micromanipulation of mechanical degrees of freedom in the quantum regime.

\begin{figure*}
    \centering
    \includegraphics[width=\linewidth]{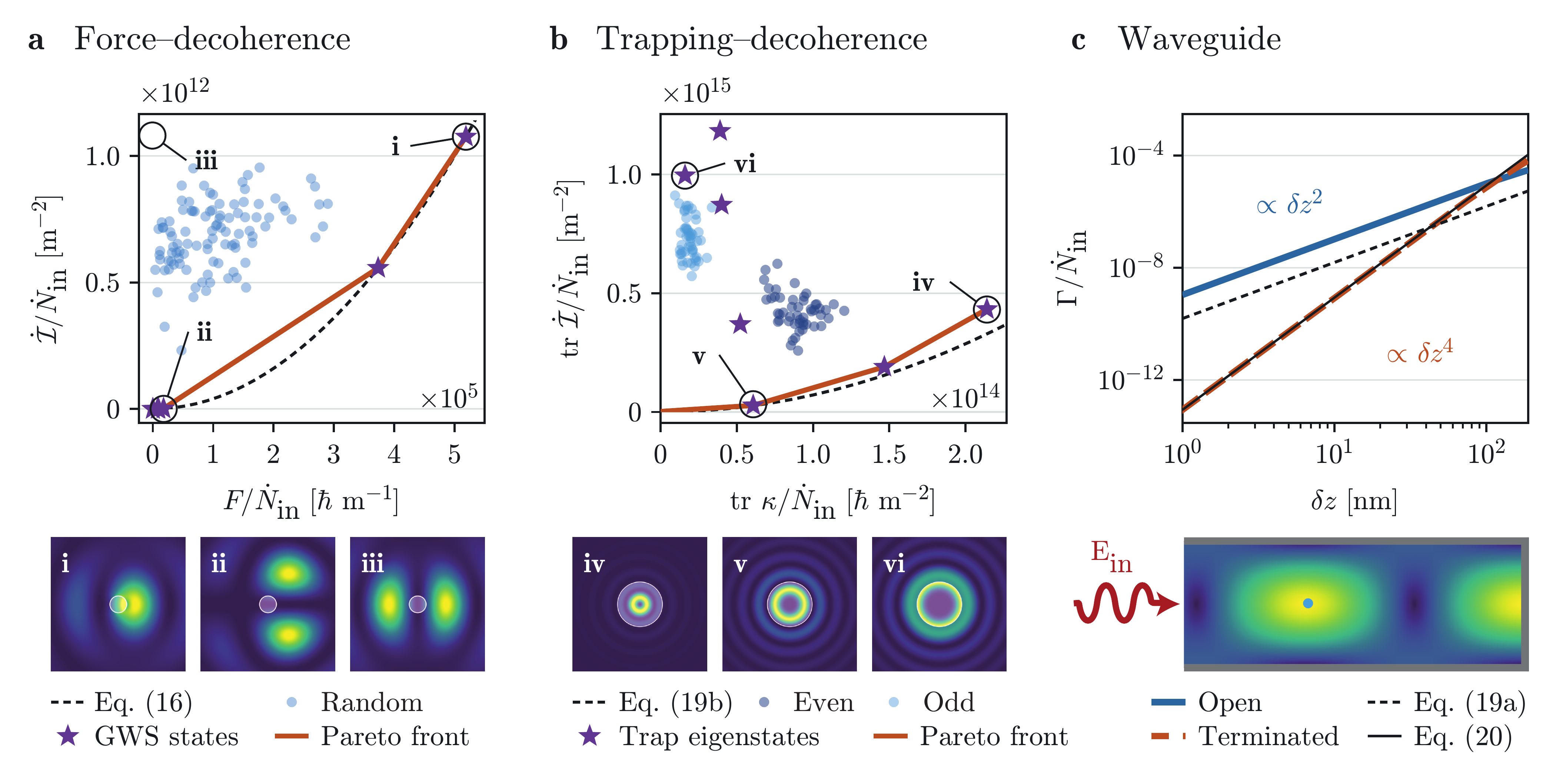}
    \caption{\textbf{Force--decoherence tradeoffs.}
        \textbf{a} Single-coordinate tradeoff for the center-of-mass displacement $x$ of a Mie sphere ($r=50$ nm, $n=1.44$) illuminated from all directions in free space ($\lambda=532$ nm).
        The dashed black curve gives the bound in Eq.~\eqref{eq:singleparticletradeoff}, which is saturated by the generalized Wigner--Smith (GWS) eigenstates (purple stars).
        The orange line gives the Pareto front, i.e., the smallest decoherence achievable for a given force. It is formed by coherent superpositions of neighboring eigenstates, because $\FImat_{mm} = 4 \GWS_m^2$ restricts all states to the convex hull of the eigenstate points. Consequently, random states (blue), which are selected uniformly out of all interacting states set by impact parameter (here dipole fields), all lie above the Pareto front.
        State (i) yields the largest momentum transfer per incident photon, whereas state (ii) corresponds to a weakly interacting eigenstate useful for decoherence suppression (see Sec.~\ref{sec:decoh_supp}). The white circles in the bottom panels indicate the particle.
        State (iii) is a coherent superposition of the GWS eigenstates (not shown in the top panel of \textbf{a}) with the most negative and most positive eigenvalues, such that their momentum transfers cancel while decoherence remains large.
        \textbf{b} Trapping--decoherence tradeoff for the scattering setup as in \textbf{a}, except $r=400$ nm.
        The eigenstates of the overall trapping matrix $-\sum_m \partial_m \GWS_m$ (purple stars) generally do not saturate the bound (dashed curve).
        Nevertheless, their superpositions form the Pareto front, since the trapping matrix and the traced Fisher-information matrix $\sum_m \FImat_{mm}$ share a common eigenbasis in this case.
        Random states are selected uniformly out of the even (dark blue) and odd (light blue) parity sector of all interacting states $\ell \leq 4$ (set by impact parameter) and filtered by the trapping condition $\kappa \succ 0$.
        \textbf{c} Suppression of translational decoherence in a rectangular waveguide ($L_x=L_y \approx 406$ nm), where the reflecting end plate breaks translational symmetry along the waveguide axis $z$ and provides an additional channel for momentum transfer. The lower panel shows the electric-field intensity of the trapping field ($\lambda=532$ nm, $\mathrm{TM}_{11}$ mode), with the particle (blue circle, $r=15$ nm, $n=1.44$) located at an antinode of the standing wave. The upper panel shows the discrimination rate per incident photon between two particle configurations separated by a longitudinal displacement $\delta z$ from the reference position. While the discrimination rate increases quadratically with displacement in the open waveguide (blue dashed line), it increases quartically, $\propto \delta z^4$, in the terminated waveguide (orange line), demonstrating the suppression of local shot noise despite finite trapping stiffness. The black dashed and solid lines give the corresponding asymptotic bounds in Eqs.~\eqref{eq:stiffness_freespace} and \eqref{eq:bound:2ndorder}, respectively. For small displacements $\delta z$, the terminated waveguide saturates the phase--decoherence bound, whereas the discrimination rate in the open waveguide exceeds its corresponding bound by a factor of $\sim k^2/k_z^2 = 7$ (see Sec.~\ref{sec:no_go}). 
    }
    \label{fig:force_dec_balance}
\end{figure*}

To understand the implications of this tradeoff for optomechanical systems, we consider the experimentally relevant regime in which the amplitudes of mechanical motion are much smaller than the characteristic length scales over which the electromagnetic field varies. For localized mechanical states, with $\confvec q=\confvec q_0+\delta\confvec q$ and $\confvec q'=\confvec q_0+\delta\confvec q'$, the discrimination rate is then determined to leading order by the sensitivity of the scattered field to the mechanical coordinates,
\begin{equation}
    \Gamma(q,q',t) \simeq \frac{1}{4} \sum_{m,n = 1}^d  \cinvec^\dagger {\FImat}_{mn}(\confvec q_0)\cinvec (\delta q_m - \delta q_m')(\delta q_n - \delta q_n') .
    \label{eq:static_fi_rate}
\end{equation}
Here, the Fisher-information matrix of the outgoing field is given by \cite{bouchet2021maximum,horodynski2021invariance,verreussel2026multiparameter,weimar2026heisenberg}
\begin{equation}
    \FImat_{mn}(\confvec q_0)=4 \Re \left[\partial_m{\rm T}^\dagger(\confvec q_0)\partial_n{\rm T}(\confvec q_0)\right].
    \label{eq:static_fi_matrix}
\end{equation}
The Fisher-information rate $\FIrate_{mn} = \cinvec^\dagger\FImat_{mn}\cinvec$ quantifies the precision with which the mechanical coordinates can be estimated from the outgoing radiation. Its appearance in the discrimination rate thus directly connects mechanical decoherence to the information about the mechanical configuration carried away by the light. The transport of information from the near field to the far field is described by a local Fisher-information flux conservation law \cite{huepfl2024continuity}.

While the local decay of mechanical coherences is thus governed by the Fisher information of the outgoing field, their relative phase evolution is governed to leading order by the optical forces, $\dot{\Theta}\simeq\sum_m F_m(\confvec q_0)(\delta q_m-\delta q_m')/\hbar$.

The phase--decoherence tradeoff \eqref{eq:tradeoff} therefore translates into a tradeoff between optical forces and the associated momentum diffusion. Specifically, for each mechanical degree of freedom $q_m$, we obtain
\begin{equation}\label{eq:singleparticletradeoff}
    \frac{4}{\hbar^2 \dot{N}_{\rm in}(t)}\frac{F_m^2(q_0)}{\FIrate_{mm}(q_0)} \leq 1,
\end{equation}
stating that at a given incident photon flux, the optical force on a mechanical system is fundamentally limited by the inflicted decoherence.

Beyond setting a limit, Eq.~\eqref{eq:singleparticletradeoff} also guides how wavefront shaping of the incoming light $\cinvec$ can be used to enhance the force relative to shot-noise heating, or vice versa. For instance, suppose that we want to enhance the force in relation to shot-noise heating of the mechanical objects in the case of  persistent illumination at fixed photon flux (laser power). This task is optimally performed by those incoming light states that saturate the inequality in \eqref{eq:singleparticletradeoff}, which are the eigenstates of the generalized Wigner--Smith matrix \eqref{eq:static_gws} since ${\GWS}_m^2(q_0) = {\FImat}_{mm}(q_0)/4$ (see Fig.~\ref{fig:force_dec_balance}\textbf{a}). For multiple mechanical degrees of freedom, further trade-offs may arise between different force components \cite{nerson2026multiobjective} and between the precisions with which different coordinates can be estimated \cite{verreussel2026multiparameter,weimar2026heisenberg}.

For practical applications it can be relevant to exert a certain total force while keeping shot noise heating as small as possible. This is optimally achieved by what we call the {\it weak-coupling strategy}: choosing those eigenstates that have the smallest nonzero eigenvalues, and thus the smallest heating rates, and then increasing the laser power. Far-detuned dipole traps~\cite{grimm2000optical} 
can be viewed as special cases of this strategy, which the $\Smat$-matrix formulation extends to arbitrary scattering systems. Note that large particles can support many such eigenstates, rendering this strategy attractive for their micromanipulation at the quantum limit. The implications of the force--decoherence tradeoff are illustrated in Fig. \ref{fig:force_dec_balance}\textbf{a}. 

Beyond optical forces and momentum diffusion, the local mechanical dynamics are governed by the optical stiffness and light-induced couplings between mechanical degrees of freedom. To account for these, we expand the master equation around the reference configuration $\confvec q_0$ up to second order in the mechanical displacements $\delta\oper{q}_m$, yielding
\begin{align}\label{eq:linmaster}
    \lind [\oper{\rho}] =&  -\frac{i}{\hbar} \left [ - \sum_{m = 1}^d F_m(q_0)\delta \oper{q}_m  + \frac{1}{2} \sum_{m,n = 1}^d \kappa_{mn}(q_0)  \delta \oper{q}_m \delta \oper{q}_n,\oper{\rho}\right ] \nonumber \\
    & +\frac{1}{\hbar^2} \sum_{m,n = 1}^d \Lambda_{mn}(q_0) \left ( \delta \oper{q}_m \oper{\rho} \delta \oper{q}_n - \frac{1}{2} \left \{\delta \oper{q}_m \delta \oper{q}_n, \oper{\rho}\right \} \right ).
\end{align}
Here, $\kappa_{mn}(q_0) = - [ \partial_m F_n(q_0) + \partial_n F_m(q_0)]/2$ is the symmetric optical stiffness matrix, while the positive Hermitian diffusion tensor 
\begin{equation}\label{eq:diffusiontensor}
    \Lambda_{mn} = \hbar^2 \cinvec^\dagger \partial_n {\rm T}^\dagger (q_0) \partial_m {\rm T}(q_0)\cinvec
\end{equation}
is proportional to the quantum geometric tensor~\cite{provost1980riemannian}. The real part of $\Lambda$ describes (correlated) shot noise acting on the mechanical degrees of freedom as quantified by the quantum Fisher-information matrix, $\Re\Lambda_{mn} = \hbar^2\cinvec^\dagger\FImat_{mn}\cinvec/4$. For the center-of-mass motion of a dipolar scatterer in free space, this momentum diffusion is the familiar photon recoil heating~\cite{jain2016direct,seberson2020distribution,sinha2022dipoles}. The imaginary part $\Im\Lambda_{mn}=-\hbar(\partial_m F_n-\partial_n F_m)/2$, in contrast, describes light-induced anti-reciprocal couplings between them \cite{PhysRevA.110.063507,PhysRevLett.133.233603}, as observed for optically bound nanoparticles \cite{rieser2022tunable,reisenbauer2024nonhermitian}. Thus, the local mechanical dynamics induced by coherent light scattering are fully characterized by the optical forces, their configuration dependence, and the Fisher-information rate of the outgoing radiation.

At a trapping equilibrium, the optical force vanishes while its derivatives determine the mechanical confinement. The force--decoherence tradeoff \eqref{eq:singleparticletradeoff} therefore does not exclude the possibility of optical trapping without shot noise.
However, in free space, the optical restoring force is generated by a configuration-dependent transfer of momentum from the trapped particle to the outgoing radiation. A finite restoring force of a harmonic trap therefore requires a first-order change of the outgoing field with the mechanical coordinate, inevitably leading to information leakage. In Sec.~\ref{sec:no_go} we formalize this using the trapping--decoherence bounds
\begin{subequations}\label{eq:stiffness_freespace}
\begin{align}
    \frac{ \kappa_{mm}^2(q_0)}{\hbar^2 k^2 \dot{N}_{\rm in}(t) \FIrate_{mm}(q_0)}\leq& 1,\\
    \frac{ [\Tr(\kappa)(q_0)]^2}{\hbar^2 k^2 \dot{N}_{\rm in}(t) \Tr(\FIrate)(q_0)}\leq& 1,
\end{align}
\end{subequations}
where $m$ denotes a center-of-mass translation of the entire mechanical system and the traces run over its three translational coordinates. In free space, optical trapping ($\kappa_{mm} > 0$) is thus always accompanied by local shot noise ($\FIrate_{mm} > 0$), so a decoherence-free optical trap with $\FIrate_{mm} = 0$ is impossible for coherent light (squeezed light can suppress recoil heating below this bound~\cite{gonzalezballestero2023suppressing}).  However, as discussed above, strong fields that only weakly interact with the particle can lead to trapping and low decoherence. 
The implications of the free-space trapping--decoherence tradeoff are illustrated in Fig.~\ref{fig:force_dec_balance}\textbf{b}. In contrast to the force--decoherence tradeoff, the eigenstates of the overall trapping matrix $-\sum_m \partial_m \GWS_m$ generally do not saturate the fundamental bound, but their superpositions still form the Pareto front in the case of the Mie sphere. 

Sec.~\ref{sec:no_go} shows that a similar tradeoff relation holds for rotational degrees of freedom between the librational trapping and librational shot noise \cite{PhysRevA.94.033828,papendell2017quantum,stickler2021quantum}, which is relevant for librational ground-state cooling \cite{troyer2026quantum,dania2025high}. It also addresses the decoherence of freely rotating degrees of freedom.

\begin{figure*}
    \centering
    \includegraphics[width=0.8\linewidth]{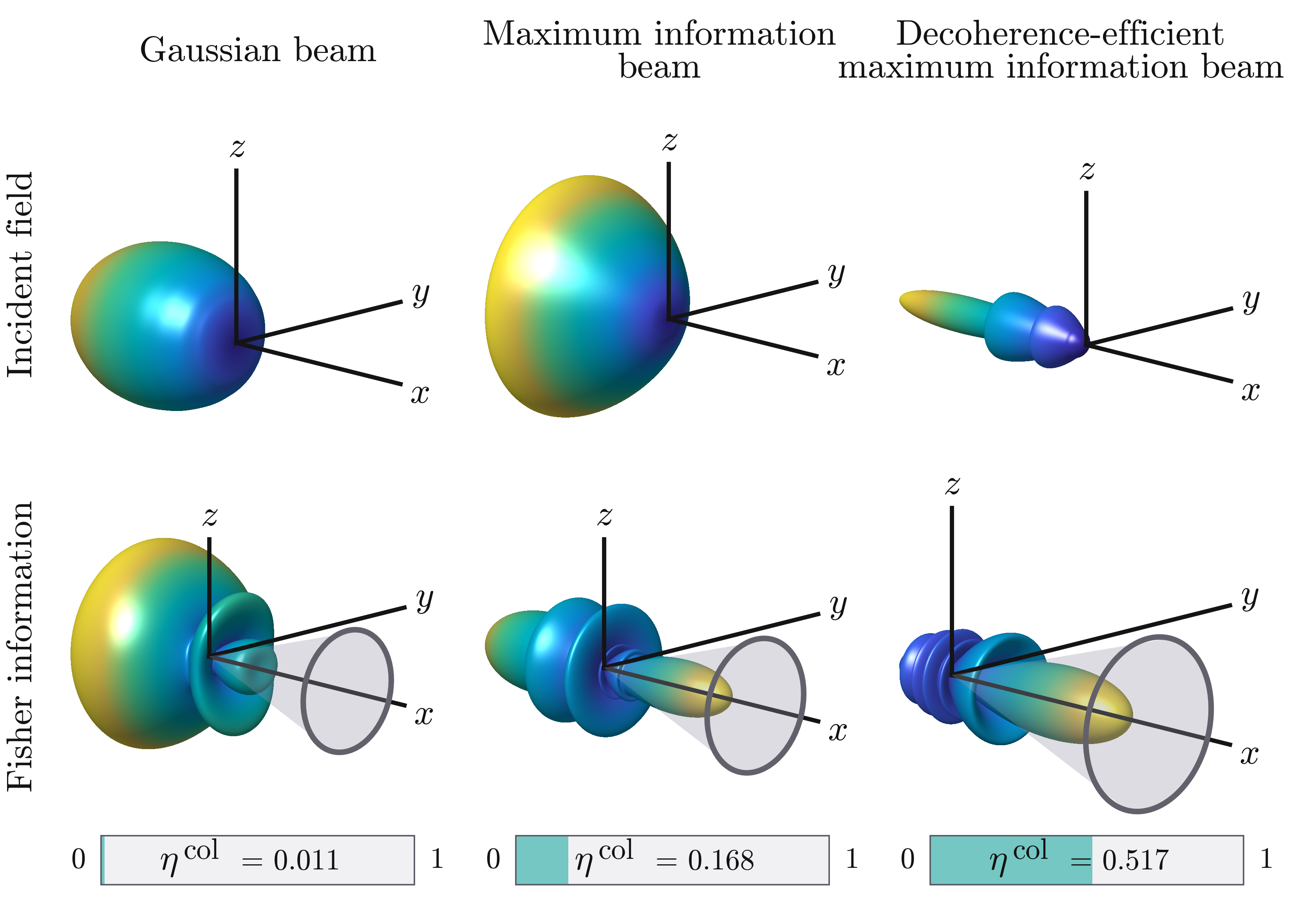}
    \caption{\textbf{Wavefront shaping for efficient information collection from a Mie sphere.}
    Radiation patterns of the incident intensity (top row) and of the radiated Fisher information (bottom row). In each panel, the radial coordinate and the color both scale as $|\Efield(\Omega)|^{2/3}$ (top row) and $[d\FIrate_{xx}/d\Omega]^{1/3}$ (bottom row) for solid angle $\Omega$, such that the enclosed volumes are proportional to the integrated intensity and Fisher-information rate, respectively.
    The incident field ($\lambda=1.55\,\mu\mathrm{m}$) is expanded in a basis of Laguerre-Gaussian beams focused at the sphere's center with waist parameter $w_0=\lambda$, retaining only modes with $\mathrm{NA}\leq\sin(60^\circ)$. The field scatters off a Mie sphere with radius $r=\lambda$ and refractive index $n=1.44$. Homodyne detection is performed within a forward cone of full opening angle $36^\circ$ (gray cone) using an optimized local oscillator. Angular distributions of the incident intensity (top row) and Fisher-information density associated with longitudinal center-of-mass motion along the $x$-axis (bottom row) are shown for a Gaussian reference beam ($\mathrm{NA}=\sin(60^\circ)$), the maximum information (MI) state, and the decoherence-efficient maximum information (DEMI) state. The corresponding efficiencies for collecting the Fisher information are approximately $1\%$,  $17\%$ and $52\%$, respectively. 
    }
    \label{fig:FI_shaping}
\end{figure*}

Relation \eqref{eq:stiffness_freespace} can be circumvented by trapping near or inside non-trivial photonic geometries (see Fig.~\ref{fig:force_dec_balance}\textbf{c}). In the presence of additional fixed scattering elements, momentum can also be transferred to these elements. This allows the optical restoring force to remain finite even when the first-order mechanical coordinate dependence of the outgoing field is suppressed. Sec.~\ref{sec:no_go_supp} shows that the geometry can be chosen such that the local shot noise is suppressed, $\FIrate_{mm}(q_0) = 0$. 
The local reduction of backaction on dipolar scatterers has already been discussed for hemispherical mirrors \cite{weiser2025backaction,gajewski2025backaction}. The tradeoff relation \eqref{eq:tradeoff} gives a universal bound for such tasks. Moreover, it shows how wavefront shaping of the input fields can be used to optimize the trapping stiffness and geometry even for particles beyond the Rayleigh regime and can be applied in the same way to other degrees of freedom. 

Suppressing first-order decoherence does not eliminate the fundamental phase--decoherence tradeoff. Then the dominant contribution to the decoherence comes from terms beyond quadratic order, such as $\Gamma(q,q',t) \simeq \partial_m^2 \FIrate_{mm}(q_0) [(\delta q_m)^2 - (\delta q_m')^2]^2/32$ for a single coordinate $q_m$, so that Eq.~\eqref{eq:tradeoff} becomes
\begin{equation}\label{eq:bound:2ndorder}
    \frac{8 \kappa_{mm}^2}{\hbar^2 \dot{N}_{\rm in} \partial_m^2 \FIrate_{mm}(q_0)} \leq 1.
\end{equation}

Finally, the conditional quantum master equation \eqref{eq:lightscatteringme} consistently describes how the detection of scattered radiation modifies the mechanical quantum state while reducing the decoherence caused by undetected light. This can be most easily seen by linearizing the innovation superoperator \eqref{eq:innovation} for localized states and calculating how the coherences $\mathbb{E} [|\bra{\confvec q} \oper{\rho}_c \ket{\confvec q'} | ]$ evolve in time.
One finds an exponential decay with the rate 
\begin{equation}
\begin{split}
\frac18 \sum_{m,n=1}^d (\FIrate_{mn}^\text{det} + \FIrate_{mn}^\text{loss}) (\delta q_m - \delta q_m')(\delta q_n - \delta q_n'),
\end{split}
\end{equation}
where the Fisher-information matrix is replaced by the sum of the Fisher information rate of detected light
\begin{subequations}\label{eq:FIdetection}
\begin{align}
    \FIrate_{mn}^{\rm det}  =& 4 \sum_\mu \Im[e^{-i\varphi_\mu} (\partial_m {\rm T}(q_0)\cinvec)_\mu] \eta_\mu \\
    &\times \Im[e^{-i\varphi_\mu} (\partial_n {\rm T}(q_0)\cinvec)_\mu] \nonumber
\end{align}
and the Fisher information rate of undetected light
\begin{align}
    \FIrate_{mn}^{\rm loss} & = 4\Re \left [ \cinvec^\dagger \partial_m {\rm T}^\dagger (q_0)  (\mat{1} - \eta) \partial_n {\rm T}(q_0) \cinvec \right ].
\end{align}
\end{subequations}
Here, $\eta$ and $\varphi$ are diagonal matrices whose entries $\eta_\mu$ and $\varphi_\mu$ specify the detection efficiency and the measured field quadrature of each outgoing mode $\mu$, respectively.  Although both contributions lead to a reduction of the ensemble-averaged coherences, their physical origins are fundamentally different. While the loss of information through undetected radiation leads to decoherence, the acquisition of information through detection leads to measurement-induced localization of the conditional mechanical state \cite{magrini2021,tebbenjohanns2021,wiseman2009quantum,PhysRevLett.129.193602}. The detected Fisher information also sets the measurement imprecision. If the records of all detected modes are combined optimally, $q_m$ is inferred with the measurement imprecision $S_m^\mathrm{imp}(q_0)=[(\FIrate^{\rm det})^{-1}(q_0)]_{mm}$. 

A practically relevant problem in quantum nanomechanics is to optimize the detected information in a given direction in relation to the undetected scattered light to enable quantum coherent cooling and micromanipulation. While this has been explored in the dipole regime~\cite{tebbenjohanns2019optimal,tandeitnik2026position}, beyond Rayleigh scattering the information radiation pattern becomes increasingly complex and has so far only been analyzed for a given illumination~\cite{PhysRevA.108.033714,laing2026optimal}. Here, we discuss this task for a spherical Mie scatterer by using Eqs.~\eqref{eq:FIdetection}. For a given mechanical coordinate $q_m$ we define the collected Fisher-information efficiency 
\begin{equation}
    \eta^\mathrm{col} = \frac{\FIrate^{\rm det}_{mm}(q_0)}{\FIrate_{mm}(q_0)},
\end{equation}
which for single-parameter estimation, coincides with the detection efficiency used for dipolar scatterers in Ref.~\cite{tebbenjohanns2019optimal}. Its physical significance follows from the imprecision--backaction relation of continuous measurement~\cite{clerk2010introduction}. Following Ref.~\cite{Rachbauer:24}, we combine the Cram\'er--Rao bound with the photon recoil noise $S_m^\mathrm{ba}=\Lambda_{mm}(q_0)$, to obtain the imprecision-backaction relation
\begin{equation}
    S_m^\mathrm{imp} S_m^\mathrm{ba} \geq \frac{\hbar^2}{4\eta^\mathrm{col}},
\end{equation}
with equality if the detected information about $q_m$ is independent of that about the other coordinates, such that the imprecision $[(\FIrate^{\rm det})^{-1}]_{mm}$ equals $1/\FIrate^{\rm det}_{mm}$ \cite{verreussel2026multiparameter}.

In the following, we consider the detection of a single coordinate $q_m$ with all other coordinates held fixed, so that equality holds and maximizing $\eta^\mathrm{col}$ minimizes the imprecision at given backaction. For a given incident state $\cinvec$, the collection efficiency is maximized by choosing $\varphi_\mu = \arg\left[i (\partial_m{\rm T}(q_0)\cinvec)_\mu\right]$, such that each detected mode contributes its full available Fisher information. The remaining optimization over incident states $\cinvec$ can be formulated as a generalized eigenvalue problem.
The resulting optimal incident state maximizes the fraction of Fisher information accessible to the detector, and we henceforth refer to it as the decoherence-efficient maximum information (DEMI) state. In contrast to the maximum information (MI) state \cite{bouchet2021maximum,Rachbauer:24}, which maximizes the detected Fisher information regardless of where the remaining information goes, the DEMI state actively suppresses the information leaking into unobserved modes, and with it the decoherence that this leakage causes.
In Fig.~\ref{fig:FI_shaping}, we perform this optimization for longitudinal center-of-mass motion using a basis of Laguerre-Gaussian input beams with waist parameter $w_0=\lambda$, retaining only those modes that satisfy $\mathrm{NA}\leq\sin(60^\circ)$. The DEMI state achieves a collection efficiency of $\eta^{\mathrm{col,opt}}\simeq52\%$, compared with $17\%$ for the MI state and around $1\%$ for a Gaussian reference beam with the same input numerical aperture. A distinctive feature of the DEMI state compared to the maximum information state is the pronounced central lobe of the incident field, which contributes negligibly to the detected Fisher information but suppresses information loss into unobserved modes through destructive interference.  
These results demonstrate that maximizing the detected Fisher information alone does not generally lead to its efficient collection, highlighting the importance of accounting for unobserved scattering channels when optimizing light-matter interactions for quantum control.

\section{Derivation of the master equation}
\label{sec:LSME}

\subsection{Classical scattering theory}

The following derivation of the light-scattering master equation is based on the theoretical formulation of classical electromagnetic scattering from quasistatic objects. Because time-independent scatterers act independently on each optical frequency, the scattering problem can be set up for a monochromatic field $\Efield_\omega$ and then extended to quasimonochromatic wavepackets to obtain input-output relations. To track the radiation responsible for momentum transfer and information transport, we resolve the propagating field into photon-flux-normalized channels entering and leaving a closed boundary $\partial\mathcal R$ around the scattering region $\mathcal R$. Choosing $\partial\mathcal R$ in a free space region, we introduce the photon-flux product
\begin{align}\label{eq:fluxproduct}
    \inner[\Efield_{\omega,1}][\Efield_{\omega,2}][] = & \frac{i \epsilon_0}{4\hbar k^2} \int_{\partial {\cal R}} d^2A(\threevec{n}) \, \left [ \Efield_{\omega,2}(\threevec r) \cdot (\threevec{n} \cdot \nabla) \Efield_{\omega,1}^*(\threevec r) \right. \nonumber \\ 
     & \left. -  \Efield_{\omega,1}^*(\threevec r) \cdot (\threevec{n} \cdot \nabla) \Efield_{\omega,2}(\threevec r) \right ],
\end{align}
where $\threevec{n}$ is the outward unit normal. For identical fields $\Efield_{\omega,1} = \Efield_{\omega,2}$, the above relation gives the net photon flux through the surface $\partial {\cal R}$ \cite{huepfl2024continuity,Hüpfl2023b}, where its sign distinguishes whether the radiation is entering or leaving $\mathcal R$. The magnitude of the photon flux fixes the channel normalization. The photon flux product \eqref{eq:fluxproduct} allows us to decompose an arbitrary field into incoming and outgoing channels using the flux-normalized surface modes $\threevec{\mathcal{E}}_{\text{in/out},\mu}$ satisfying 
\begin{equation}
\begin{split}
    \inner[\threevec{\mathcal{E}}_{\text{in},\mu}][\threevec{\mathcal{E}}_{\text{in},\mu'}][] =& -\delta_{\mu\mu'}, \quad 
    \inner[\threevec{\mathcal{E}}_{\text{out},\mu}][\threevec{\mathcal{E}}_{\text{out},\mu'}][] = \delta_{\mu\mu'}\\
    \inner[\threevec{\mathcal{E}}_{\text{in},\mu}][\threevec{\mathcal{E}}_{\text{out},\mu'}][] =& 0,
\end{split}
\end{equation}
where $\threevec{\mathcal{E}}_{\text{in/out},\mu}$ is a basis for the incoming/outgoing channel space. For example, the free-space plane wave $\threevec E_\omega(\threevec r) = \threevec E_\omega e^{i\threevec k \cdot\threevec r}$ of amplitude $\threevec E_\omega$ and wavevector $\threevec k$ can be expanded in incoming and outgoing far-field vector waves
\begin{equation}
    \threevec{\mathcal{E}}_{\text{in/out},\threevec n,s}(\threevec r) = \pm i \sqrt{\frac{2\hbar k}{\epsilon_0}} \threevec t_{\threevec n,s} \frac{e^{\mp ikr}}{r} \delta(\threevec{n} \pm \threevec{r}/r).
\end{equation}
of polarization $\threevec t_{\threevec n,s}$, where the scattering region is a sphere of radius $R$ with $k R \gg 1$.

Considering only propagating electromagnetic fields, any field can be decomposed into incoming and outgoing components, with channel amplitudes
\begin{equation}
\cin_\mu=-\inner[\threevec{\mathcal{E}}_{\mathrm{in},\mu}][\Efield_\omega][], \quad \cout_\mu=\inner[\threevec{\mathcal{E}}_{\mathrm{out},\mu}][\Efield_\omega][].
\end{equation}
The coefficients $|\cin_\mu|^2$ and $|\cout_\mu|^2$ therefore quantify the incoming and outgoing photon-flux in channel $\mu$. For the above example of free space, the corresponding incoming and outgoing channel coefficients can be calculated as 
\begin{subequations}
\begin{align}
    \cin_{\threevec n,s} & = \sqrt{\frac{2 \epsilon_0 \pi^2}{\hbar k^3}} (\threevec t^*_{\threevec n,s} \cdot \threevec E_\omega) \delta(\threevec{n}-\threevec{k}/k), \\
    \cout_{\threevec n,s} & = \sqrt{\frac{2 \epsilon_0 \pi^2}{\hbar k^3}} (\threevec t^*_{\threevec n,s} \cdot \threevec E_\omega) \delta(\threevec{n}-\threevec{k}/k).
\end{align}    
\end{subequations}
The channel amplitudes should here be understood as distributions over $\threevec n$, with ideal plane-wave components localized at a single propagation direction. For a pure plane wave, this localization leads to a divergent total photon flux. A finite flux is recovered for a wavepacket with finite angular spread, corresponding to a beam of finite transverse extent.

For a fixed mechanical configuration $\confvec q$, we consider a linear, time-independent, source-free medium with constitutive relations $\Dfield_\omega=\epsilon(\threevec r,\confvec q,\omega)\Efield_\omega$ and $\Bfield_\omega=\mu(\threevec r,\confvec q,\omega)\Hfield_\omega$.
Linearity and time-translation invariance then imply the scattering relation
\begin{equation}
    \coutvec(\confvec{q}) = \Smat(\confvec q,\omega) \cinvec.
\end{equation}

For a lossless scatterer, Poynting's theorem implies vanishing net energy- and thus photon-flux through the closed surface $\partial\mathcal R$,
\begin{equation}
    0  = \inner[\Efield_\omega][\Efield_\omega][]  = -\cinvec^\dagger\cinvec  +\coutvec^\dagger\coutvec.
\end{equation}
Using the scattering relation, this implies the unitarity of $\Smat(\confvec q,\omega)$.

The monochromatic description specifies how each frequency is scattered, but it does not resolve {\it when} radiation enters or leaves the scattering region. We therefore extend the channel amplitudes to slowly varying temporal envelopes centered at the carrier frequency $\omega$, with the envelope coefficients
\begin{equation}
    \cin_\mu(t) = \frac{1}{\sqrt{2 \pi}}\int_{-\infty}^\infty  d \omega' \cin_\mu(\omega+\omega') e^{-i \omega' t},
\end{equation}
where $\cin_\mu(\omega+\omega')$ is the spectral amplitude of mode $\mu$ at frequency $\omega+\omega'$. For the outgoing coefficients $\cout$ a corresponding relation can be found. In this narrowband limit, the same spatial channel basis can be used for all frequency components of the wavepacket, $\threevec{\mathcal{E}}_{\mathrm{in/out},\mu}(\omega+\omega')\simeq\threevec{\mathcal{E}}_{\mathrm{in/out},\mu}(\omega)$. The temporal amplitudes can equivalently be obtained by projecting the field envelope,
\begin{equation}
    \cin_\mu(t) = -\inner[\threevec{\mathcal{E}}_{\mathrm{in},\mu}] [\Efield_\omega(t)] [],
    \quad
    \cout_\mu(t) = \inner[\threevec{\mathcal{E}}_{\mathrm{out},\mu}][\Efield_\omega(t)][].
\end{equation}
Crucially, the flux normalization carries over to the temporal amplitudes so that the channel amplitudes measure the instantaneous photon flux into and out of the system, i.e. $\cinvec^\dagger(t) \cinvec(t) = \dot{N}_\text{in}(t)$ and $\coutvec^\dagger(t) \coutvec(t) = \dot{N}_\text{out}(t)$. In general, the scattering states need not emerge instantaneously after reaching the scatterer and the outgoing field at time $t$ therefore depends on the incident field at earlier times \cite[Sec.~2.3]{nussenzveig1972causality}
\begin{equation}
    \coutvec(t) = \frac{1}{\sqrt{2\pi}}\int_{-\infty}^t  d\tau \Smat(\confvec{q},t-\tau) \cinvec(\tau),
\end{equation}
where
\begin{equation}
    \Smat(\confvec q,\tau)  = \frac{1}{\sqrt{2\pi}}\int_{-\infty}^{\infty}d\omega'\Smat(\confvec q,\omega+\omega') e^{-i\omega'\tau}.
\end{equation}
Finally in the sudden approximation,  we assume that the duration of the scattering response, including the Wigner--Smith time delay \cite{PhysRev.98.145,PhysRev.118.349,Brouwer1997,Brouwer1999}, is short compared to the envelope timescale. We further assume that the mechanical configuration changes negligibly during this response time, so that the outgoing field is determined by the instantaneous configuration. Retarded, velocity-dependent forces, such as dynamical backaction in cavity optomechanics or cavity cooling by coherent scattering \cite{delic2019,gonzalezballestero2019theory}, are therefore outside the present description. Defining $\Smat(\confvec q) = \Smat(\confvec q,\omega)$ then gives
\begin{equation}
    \coutvec(t) \simeq \frac{1}{\sqrt{2\pi}}\int_{-\infty}^t  d\tau \Smat(\confvec{q},t-\tau) \cinvec(t) = \Smat(\confvec{q}) \cinvec(t).
\end{equation}

\subsection{Canonical quantization and collision model}

To set up the collision model, we generalize the scattering description to quantized electromagnetic fields. For that purpose, we promote the classical amplitudes $\cin_\mu(t)$, which quantify the photon flux entering the scattering region, to annihilation operators of photons in the corresponding temporal scattering channels. In the following, we derive the corresponding commutation relations by canonically quantizing the global radiative field. For this we use the scalar product $(\Efield_1,\Efield_2)$ \cite{Leonhardt_2003} for the electromagnetic positive-frequency solutions $\Efield_1,\Efield_2$, normalized such that $(\Efield,\Efield)$ gives the total photon number carried by the wavepacket given by $\Efield$. Choosing a complete orthonormal basis of positive-frequency solutions $\Efield_k(t,\threevec r)$, canonical quantization gives
\begin{equation}
\oper{E}^{I,+}(t,\threevec{r})=\sum_k \oper c_k \Efield_k(t,\threevec{r}).
\end{equation}
Here $\oper E^{I,+}$ is the positive-frequency electric-field operator in the interaction picture, and the operators $\oper c_k$ satisfy the canonical commutation relations $[\oper{c}_k,\oper{c}_{k'}^\dagger] = \delta_{kk'}$ and $[\oper{c}_k,\oper{c}_{k'}] = 0$. The interaction picture is defined with respect to the stationary electromagnetic Hamiltonian of the system without any scatterers, so that $\oper E^{I,+}(t)$ solves the corresponding Maxwell equations.

Canonical quantization describes the field in terms of global solutions, whereas scattering is naturally expressed through the radiation entering and leaving $\partial\mathcal R$. To connect these descriptions, we introduce the mapping ${\cal T}_{\rm in}$ that maps those propagating global wavepacket fields $\Efield$ that cross the boundary $\partial \mathcal{R}$ onto the corresponding incoming boundary fields $\Psi$,
\begin{equation}
    {\cal T}_{\rm in}[\Efield](\threevec r,t) = \Psi(\threevec r,t) = \sum_\mu \cin_\mu(t)\threevec{\mathcal{E}}_{\mathrm{in},\mu}(\threevec r),
\end{equation}
for $\threevec r\in\partial\mathcal R$. Because the photon flux is a rate, integrating it over the complete wavepacket gives the number of photons carried through the boundary. We therefore define the boundary inner product,
\begin{equation}
    \langle\langle \Psi_1, \Psi_2 \rangle\rangle = - \int_{-\infty}^{\infty}dt \inner[\Psi_1(t)][\Psi_2(t)][].
    \label{eq:temporal_boundary_product}
\end{equation}
The negative prefactor compensates the negative sign of the incoming fluxes, so that the boundary norm is positive,
\begin{equation}
    \langle\langle {\cal T}_\mathrm{in}[\Efield],{\cal T}_\mathrm{in}[\Efield]\rangle\rangle = \int_{-\infty}^{\infty} dt \dot N_\mathrm{in}(t).
\end{equation}

We now consider wavepackets that cross $\partial\mathcal R$ only once in the incoming and once in the outgoing direction, so that
\begin{equation}
    \langle\langle  {\cal T}_{\rm in}[\Efield], {\cal T}_{\rm in}[\Efield] \rangle\rangle  = (\Efield,\Efield),
    \label{eq:boundary_isometry}
\end{equation}
and thus ${\cal T}_{\rm in}$ is an isometry and preserves the inner product between the global and boundary representations. 

We now coarse grain the time axis by dividing time into intervals $[t_m,t_{m+1}]$, where $\Delta t = t_{m+1} - t_m$. Because the scattering time $\tau_{\rm scatt}$ is much shorter than the timescale $\tau_{\rm env}$ on which the beam envelope changes, we can choose $\Delta t$ such that
\begin{equation}
    \omega^{-1},\tau_{\rm scatt} \ll \Delta t \ll \tau_{\rm env},
\end{equation}
and define the annihilation operators for incoming photons within the $m$-th time interval \cite{CICCARELLO20221}
\begin{equation}\label{eq:temporal_annihilation_operator}
    \oper a_{m,\mu} = - \frac{1}{\sqrt{\Delta t}} \int_{t_m}^{t_{m+1}} dt \sum_k \inner[\threevec{\mathcal{E}}_{{\rm in},\mu}] [{\cal T}_{\rm in}[\Efield_k](t)] [] \oper{c}_k
\end{equation}
so that 
\begin{equation}\label{eq:canoncommut}
    [\oper a_{m,\mu},\oper a_{m',\mu'}^\dagger] = \delta_{mm'}\delta_{\mu\mu'}.
\end{equation}

The annihilation operators of incoming states can now be used to define the quantum coherent state $|\cinvec(t)\rangle$ of the incoming light field through
\begin{equation}
    \oper a_{m,\mu}\ket{\cinvec} = \sqrt{\Delta t}\cin_\mu(t_m)\ket{\cinvec}
\end{equation}
as well as number states
\begin{equation}
\ket{\modevec N_m}=\prod_{\mu}\frac{1}{\sqrt{N_{m\mu}!}} \left(\oper a^\dagger_{m,\mu}\right)^{N_{m\mu}}
\ket{{\rm vac}},
\end{equation}
with $[\modevec N_m]_\mu = N_{m\mu}$ so that $\oper a_{m\mu}^\dagger \oper{a}_{m\mu} |\modevec N_m\rangle = N_{m\mu} \ket{\modevec N_m}$. Upon scattering from the mechanical objects with configuration $q$, this state transforms according to the classical $\Smat$-matrix to
\begin{equation}\label{eq:smatrixaction}
    |\coutvec(t)\rangle = {\cal S}(q) |\cinvec(t)\rangle = |{\Smat}(q)\cinvec(t)\rangle,
\end{equation}
where ${\cal S}(q)$ denotes the unitary scattering operator and we assumed that ${\cal S}(q) |{\rm vac}\rangle = |{\rm vac}\rangle$. Note that the dynamical phase of the vacuum state can give rise to Casimir forces \cite{Rachbauer:24}, which can be included separately in the mechanical Hamiltonian $\oper H_{\rm s}$.

The corresponding electromagnetic Fock spaces of incoming light fields factorize into a product of Fock spaces, one per time bin,
\begin{equation}
    \mathcal H_{\mathrm{em}} \simeq \bigotimes_m \mathcal H_{\mathrm{em},m},
\end{equation}
so that each bin acts as an {\it ancilla} in the sense of collision models~\cite{CICCARELLO20221}: an auxiliary quantum system that interacts once with the mechanical system and is then traced out or measured.
In addition, we assume that the incident electromagnetic state factorizes between temporal bins,
\begin{equation}
    \oper\rho_{\mathrm{em}} \simeq \bigotimes_m \oper\rho_{\mathrm{em},m}.
\end{equation}
This excludes quantum correlations between distinct bins but is satisfied for example by pure coherent input fields, whose amplitudes may remain phase coherent over temporal bins. As the outgoing field does not return to the scattering region, each bin acts as a fresh electromagnetic ancilla. 

We can now derive the unconditional light-scattering master equation within the framework of collision models \cite{CICCARELLO20221,gross2018qubit}. 
Working in the interaction picture with respect to the purely mechanical Hamiltonian ${\oper H}_{\rm s}$, we denote by ${\cal U}_m$ the collision map, which is the joint unitary operator describing the interaction between the mechanical system and the $m$th electromagnetic ancilla. Tracing out the ancilla after each collision yields the discrete evolution
\begin{equation}\label{eq:update}
    \oper{\rho}(t_{m+1}) = {\rm tr}_{{\rm em},m} \left[ {\cal U}_m \left(\oper{\rho}(t_m) \otimes \oper{\rho}_{{\rm em},m}\right) {\cal U}_m^\dagger \right].
\end{equation}

We now consider mechanical systems, where the typical timescale of mechanical motion $\tau_{\rm mech}$ is long compared to the time bins $\tau_{\rm mech} \gg \Delta t$, such that we can separate the optical collision from the slower intrinsic mechanical evolution within each coarse-grained time step.
Within this approximation, the collision map is approximately diagonal in the mechanical configuration $\confvec q$ so that the collision map is
\begin{equation}
    {\mathcal U}_m  = \int d\confvec q\ket{\confvec q}\bra{\confvec q} \otimes {\mathcal S}_m(\confvec q),
\end{equation}
where ${\cal S}_m(\confvec q)$ is the electromagnetic scattering operator for fixed mechanical configuration $q$, see Eq.~\eqref{eq:smatrixaction}. 
This map describes a superposition of momentum kicks onto the mechanical system. Specifically, the coherences of this map are
\begin{equation}
    \langle q | \oper{\rho}(t_{m+1})|q'\rangle  =  C_m(\confvec q,\confvec q') \langle q|\oper{\rho}(t_m)|q'\rangle,
\end{equation}
where for an incoming pure optical state $\ket{\psi_m}$,
\begin{equation}
    C_m(\confvec q,\confvec q') = \langle\psi_m| {\cal S}^\dagger (\confvec q') {\cal S}(q)|\psi_m\rangle.
\end{equation}
In the relevant case of an incoming coherent state of light $|\cinvec\rangle_m$, where $\oper a_{m,\mu}\ket{\cinvec}_m \simeq \sqrt{\Delta t}\cin_\mu(t_m)\ket{\cinvec}_m$, we find
\begin{equation}
   C_m(\confvec{q},\confvec{q}')  = \exp\Bigg ( \Delta t \left [ \cinvec^\dagger(t_m) {\Smat}^\dagger (q')  {\Smat}(q) \cinvec(t_m) - \dot{N}_{\rm in}(t_m)  \right ] \Bigg),
\end{equation}
where the prefactor $\Delta t$ results from the flux normalization and the commutation relation \eqref{eq:canoncommut}. This is the finite time interval update for the Lindblad dissipator
\begin{equation}\label{eq:lindbladian_Smat}
    \lind[\oper{\rho}] = \sum_\mu \left ( \oper{K}_\mu \oper{\rho} \oper{K}_\mu^\dagger - \frac{1}{2} \{ \oper{K}^\dagger_\mu \oper{K}_\mu, \oper{\rho} \} \right ),
\end{equation}
with the Lindblad operators
\begin{equation}
\oper K_\mu =\left[\Smat(\oper{\confvec q})\cinvec\right]_\mu = \cin_\mu + i \oper L_\mu,
\end{equation}
where we used the $T$-matrix convention $\Smat = \mat{1} + i \mat{T}$ for the last equality. Inserting this decomposition into Eq.~\eqref{eq:lindbladian_Smat} and collecting the terms linear in $\oper L_\mu$ into a commutator yields the Lindbladian Eq.~\eqref{eq:lindbladian}. Since $\Delta t\ll\tau_{\rm mech}$, $\oper q$ is constant within each bin, and returning to the Schr\"odinger picture adds the commutator with $\oper H_{\rm s}$.

\subsection{Continuous homodyne monitoring}

\begin{figure}
    \centering
    \includegraphics[width=1\linewidth]{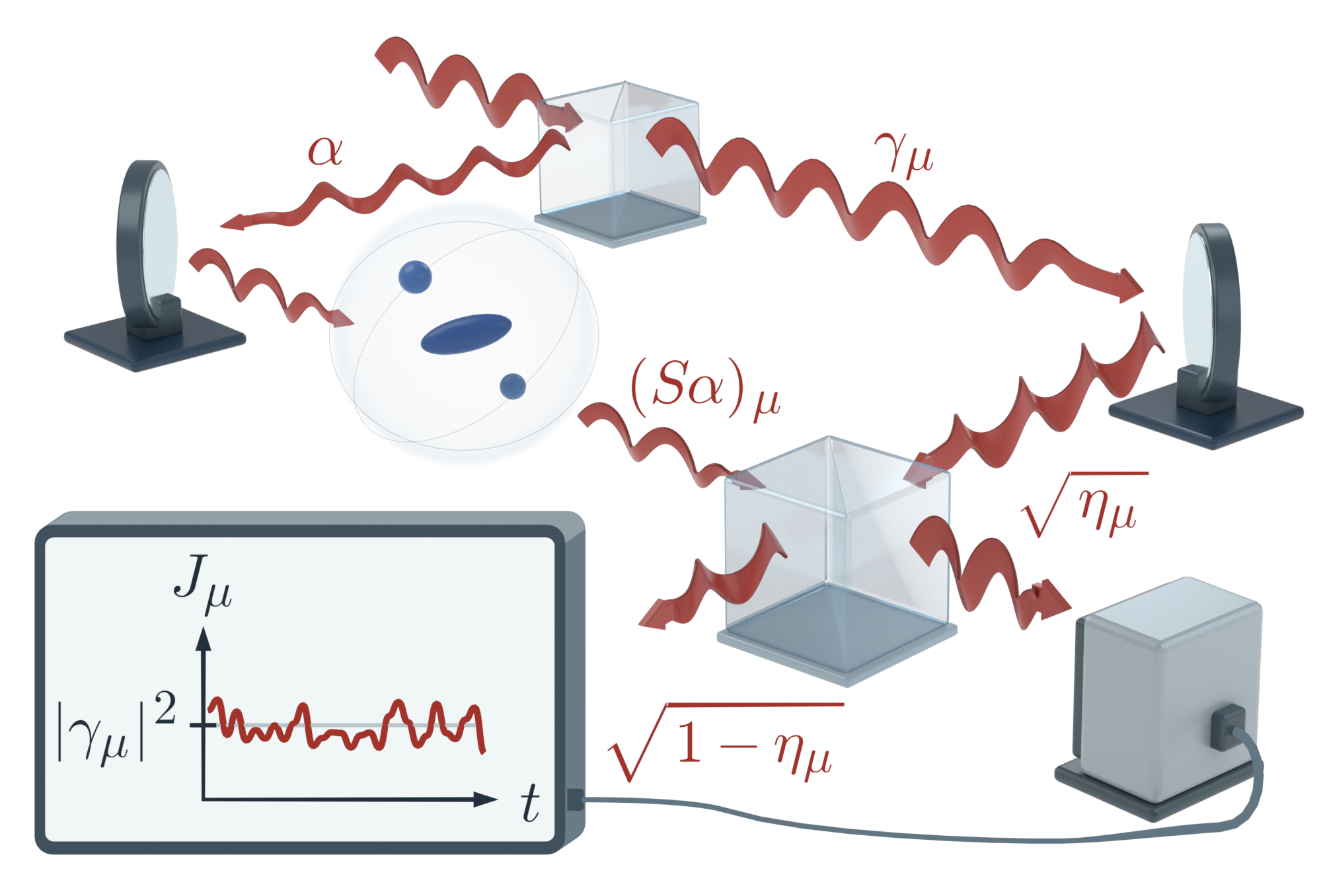}
    \caption{\textbf{Schematic of the homodyne monitoring scheme.}
    During the scattering process (sudden approximation), the incident field is split by an unbalanced beam splitter into an interacting part $\cinvec(t)$ and a strong local-oscillator reference. Most of the intensity is directed into the local-oscillator arm. After the scattering process, the outgoing field is recombined with the unscattered local oscillator $\cLOvec(t)$ on a second unbalanced beam splitter. The resulting field is detected by a photodetector. In the strong-local-oscillator limit, many photons are detected within each time bin, so the discrete count record can be approximated by a continuous photocurrent $J_\mu$ with $\int_{t_m}^{t_m+\Delta t} J_\mu(t) dt = N_{m\mu}$.}
    \label{fig:homodyne}
\end{figure}

The conditional master equation for continuous homodyne monitoring of the scattering channels is obtained by replacing the ancilla trace in \eqref{eq:update} by a conditional measurement update. To describe the homodyne measurement we add to the total scattered field ${\Smat}(\oper q) \cinvec$ the local oscillator field $\cLOvec$ (see Fig.~\ref{fig:homodyne}), that has not interacted with the particle. Physically this is realized by unitarily combining the scattered fields with the local oscillator, implying that the two are globally orthogonal,
\begin{equation}\label{eq:orthogonality}
    \sum_\mu [{\Smat}(q) \cinvec]_\mu \gamma_\mu^* = 0,
\end{equation}
for all possible values of $q$. Here we use the convention that any linear transformation of the scattered fields caused by the unitary transformation of the homodyne detector is included in the $\Smat$-matrix.

We then perform a photon number measurement of the total field ${\Smat}(\oper q) \cinvec+\cLOvec$. The resulting measurement record contains the number of photons $N_{m\mu}$ detected in the $m$-th time bin $[t_m,t_{m+1}]$ in mode $\mu$. Collecting these numbers in the vector $\modevec N_m$ for each bin $m$, the conditional update of the mechanical state becomes
\begin{equation}\label{eq:conditionalupdate}
\oper \rho_c(t_{m+1}) = \frac{\oper M(\modevec N_m)\oper\rho_c(t_m)\oper M^\dagger(\modevec N_m)}{{\rm Prob}(\modevec N_m)} = \frac{\Phi_m(\oper \rho_c)}{{\rm Prob}(\modevec N_m)},
\end{equation}
where the Kraus operators describe the photon-number measurement 
\begin{equation}
\oper M(\modevec N_m)=\braket{\modevec N_m} {{\Smat}(\oper q)\cinvec + \cLOvec}.
\end{equation}
Here, we assume that all outgoing modes are detected in the outgoing channel basis with unit efficiency. A change of measurement basis and finite detector efficiency will be included later on. Specifically, the Kraus operators are
\begin{align}
    \oper{M}(\modevec N_m)  = &  \exp \left ( -\frac{\Delta t}{2} | {\Smat}(\oper q) \cinvec + \cLOvec |^2 \right )\nonumber\\
    & \times \prod_\mu \frac{\Delta t^{N_{m\mu}/2}}{\sqrt{N_{m\mu}!}} \left ( [{\Smat}(\oper q) \cinvec]_\mu + \gamma_\mu \right )^{N_{m\mu}}.
\end{align}
To proceed, we define the measurement operators $B_{\mu}(q) = e^{-i \varphi_\mu} [{\Smat}(q) \cinvec]_\mu$ with the local oscillator phase $\gamma_\mu = e^{i \varphi_\mu} |\gamma_\mu|$. Using Eq.~\eqref{eq:orthogonality}, the configuration space matrix elements
\begin{equation}
    \langle q |\Phi_m(\oper \rho_c) |q'\rangle = C_m(q,q') D_m(q,q') \langle q|\oper{\rho}_c(t_m)|q'\rangle,
\end{equation}
can be written in terms of the measurement backaction kernel
\begin{align}
    D_m(q,q') = & \prod_\mu \frac{e^{- \Delta t |\gamma_\mu|^2}}{N_{m\mu}!}(|\gamma_\mu|^2 \Delta t)^{N_{m\mu}} e^{-\Delta t B_{\mu}(q) B_{\mu}^*(q')}  \nonumber \\
    & \times \left [ 1 + \frac{B_\mu(q) + B_\mu^*(q')}{|\gamma_\mu|} + \frac{B_\mu(q) B_\mu^*(q')}{|\gamma_\mu|^2} \right ]^{N_{m\mu}}
\end{align}
For large local-oscillator fluxes $|\gamma_\mu|^2 \Delta t \gg 1$, this can be approximated as
\begin{align}\label{eq:updatemeasure}
    D_m&(q,q') = \prod_\mu {\cal N}_{m\mu} \exp \Biggl [  \sum_\mu\frac{N_{m\mu}}{|\gamma_\mu|} [B_\mu(q) + B_\mu^*(q')] \nonumber\\
    & + \sum_\mu (N_{m\mu} - |\gamma_\mu|^2 \Delta t) \frac{B_{\mu}(q) B_{\mu}^*(q') }{|\gamma_\mu|^2}\nonumber \\
    &  - \sum_\mu \frac{N_{m\mu}}{2|\gamma_\mu|^2} [B_\mu(q) + B_\mu^*(q')]^2 \Biggr ]
\end{align}
Here, we used the central limit theorem to approximate the Poisson distribution through the normal distribution
\begin{equation}
    {\cal N}_{m\mu} = \frac{1}{\sqrt{2\pi |\gamma_\mu|^2\Delta t}} \exp \left ( -\frac{(N_{m\mu} - |\gamma_\mu|^2 \Delta t)^2}{2 |\gamma_\mu|^2 \Delta t} \right ). 
\end{equation}

The probability for measuring the photon numbers $\modevec N_m$ is
\begin{align}
{\rm Prob}(\modevec N_m)= & {\rm tr}\left[\oper M^\dagger({\modevec N_m})\oper M({\modevec N_m})\oper\rho_c(t_m)\right] \nonumber \\
= & {\rm tr} \Biggl ( \oper \rho_c(t_m) \exp \left [ -\Delta t |{\Smat}( \oper q) \cinvec + \cLOvec|^2 \right ] \nonumber \\
    & \times \prod_\mu \frac{\Delta t^{N_{m\mu}}}{N_{m\mu}!} |[{\Smat}(\oper q)\cinvec]_\mu +\gamma_\mu|^{2N_{m\mu}} \Biggr ).
\end{align}
For large photon fluxes, e.g. if the local oscillator field is strong $\sqrt{\Delta t} |\gamma_\mu| \gg 1$, and assuming that the measurement in a single time bin changes the mechanical state only weakly, this can be approximated through the normal distribution
\begin{align}\label{eq:probcentlim}
    {\rm Prob} &(\modevec N_m)  \simeq \prod_\mu\frac{1}{\sqrt{2\pi |\gamma_\mu|^2\Delta t}} \nonumber \\
    & \times \exp \left ( -\frac{(N_{m\mu} - |\gamma_\mu|^2 \Delta t - 2 |\gamma_\mu|{\rm Re}[\langle B_\mu\rangle_m]\Delta t )^2}{2 |\gamma_\mu|^2 \Delta t} \right ),
\end{align}
where we defined the conditional expectation value
\begin{equation}
    \langle B_\mu \rangle_m = {\rm tr}\left ( \oper \rho_c(t_m)  B_\mu(\oper{\confvec{q}})  \right ).
\end{equation}
The probability distribution \eqref{eq:probcentlim} implies that we can stochastically unravel the binned photon number vector ${\bf N}_m$ through a continuous photocurrent
\begin{equation}
    N_{m\mu} = \int_{t_m}^{t_m+\Delta t} J_\mu(t) dt,
\end{equation}
where
\begin{equation}\label{eq:unravel}
     J_\mu(t) dt = |\gamma_\mu|^2 dt + 2 |\gamma_\mu| {\rm Re}[\langle B_\mu\rangle_m] d t +|\gamma_\mu| d W_{\mu}
\end{equation}
with the stochastic Wiener increments $\mathbb{E}[d W_{\mu}] = 0$ and
\begin{equation}
     \mathbb{E}[d W_{\mu} d W_{\nu}] = \delta_{\mu \nu}dt.
\end{equation}
Inserting the unraveling Eq.~\eqref{eq:unravel} into Eq.~\eqref{eq:updatemeasure} and using \eqref{eq:orthogonality} gives
\begin{equation}
   \langle q| \oper \rho_c(t_{m+1})|q'\rangle = C_m(q,q') H_m(q,q') \langle q|\oper \rho_c(t_m)|q'\rangle
\end{equation}
where
\begin{align}
    H_m &(q,q') = \prod_\mu \exp \Biggl [ - \frac{\Delta t}{2} \left ( B_\mu(q) + B_\mu^*(q') - 2 {\rm Re}[\langle B_\mu \rangle_m] \right )^2 \nonumber\\
    & + \left ( B_\mu(q) + B_\mu^*(q') - 2 {\rm Re}[\langle B_\mu \rangle_m] \right ) \int_{t_m}^{t_{m+1}} d W_{\mu} \Biggr ].
\end{align}
Since $B_\mu(q) = e^{-i\varphi_\mu}[\cin_\mu + i L_\mu(q)]$, the configuration-independent contribution of $\cin_\mu$ cancels in $H_m(q,q')$, so that only $i e^{-i\varphi_\mu}L_\mu(\confvec{q})$ enters the innovation. Itô's rule shows that this update is generated by the master equation for the conditional state Eq.~\eqref{eq:lightscatteringme} for $\eff_\mu = 1$. We now model finite efficiency by setting a finite transmissivity $\eff_\mu$ of a beamsplitter in front of the detector (see Fig.~\ref{fig:homodyne}). The resulting detected signal amplitude thus becomes $\sqrt{\eff_\mu} [\Smat \cinvec]_\mu$ and the signal amplitude in the undetected mode $\sqrt{1-\eff_\mu} [\Smat \cinvec]_\mu$ is traced out. With this change $\lind$ is unchanged, while $\mathcal{H}_\mu \to \sqrt{\eff_\mu} \mathcal{H}_\mu$. Finally, subtracting the known contributions of the local oscillator and of the unscattered field from the photocurrent yields the measurement record~\eqref{eq:records},
\begin{equation}
    d r_{\mu} = \frac{J_\mu\, dt - |\gamma_\mu|^2 \eff_\mu d t}{|\gamma_\mu| \sqrt{\eff_\mu}} - 2\sqrt{\eff_\mu}\,\Re\!\left[e^{-i\varphi_\mu}\cin_\mu\right] d t.
\end{equation}

\section{No-go theorem for decoherence-free trapping}
\label{sec:no_go}

The force--decoherence tradeoff \eqref{eq:singleparticletradeoff} does not exclude that a decoherence-free trap can be designed, where at the trapping minimum both the  optical force and the decoherence rate vanish. However we will next see that in free space global (angular) momentum conservation laws constrain the restoring force by the Fisher information carried away by the field, implying a no-go theorem. Whereas the optical Earnshaw theorem~\cite{ashkin1983stability} rules out stable trapping by the scattering force alone, the result derived here rules out optical trapping without information leakage. We first establish this no-go result and then discuss the separate possibility of decoherence free rotational degrees of freedom.

Specifically, in free space, an optically trapped translational or rotational coordinate $q_m$ of the whole system cannot be decoherence free. At the equilibrium configuration, we will see in this section that in free space the corresponding optical stiffness satisfies
\begin{equation}
    \frac{\vert\kappa_{mm}\vert^2}{\hbar^2 \left[\dot N_{\rm in}\cinvec^\dagger\Smat^\dagger\mat K_m^2\Smat\cinvec
    - \left(\cinvec^\dagger\Smat^\dagger\mat K_m\Smat\cinvec\right)^2\right]}
    \leq \frac{\FIrate_{mm}}{\dot N_{\rm in}},
    \label{eq:free_trap_bound_single}
\end{equation}
where $\mat K_m$ is the Hermitian matrix generator of the corresponding translation or rotation of the electromagnetic field in mode space. For instance, for translations $\mat K_m$ is the wavevector component (e.g. in the basis of plane waves, set by $k$ vector and polarization index $s$, we have $(\mat{K}_m)_{(\threevec{n},s),(\threevec{n}',s')} = \delta(\threevec{n}-\threevec{n}') \delta_{ss'} k n_m$), while for rotations it is the corresponding generator of rotations. Thus the variance of the field generator limits how much trapping stiffness can be generated for a given Fisher-information leakage. We note that momentum is conserved in the equilibrium position implying $\cinvec^\dagger {\Smat}^\dagger \mat K_m {\Smat} \cinvec = \cinvec^\dagger \mat K_m\cinvec$.

To see Eq.~\eqref{eq:free_trap_bound_single} we use the conservation of linear or angular momentum in free space, i.e. $\partial_m\Smat=-i[\mat K_m,\Smat]$, which gives
\begin{equation}
    - \hbar\cinvec^\dagger\left(\Smat^\dagger\mat K_m\Smat-\mat K_m\right)\cinvec =\hbar\cinvec^\dagger\GWS_m\cinvec.
\end{equation}
Thus, the generalized force is equal to the difference of the incoming momentum flux $\hbar\cinvec^\dagger \mat K_m \cinvec$ minus the outgoing momentum flux $\hbar\cinvec^\dagger\Smat^\dagger\mat K_m\Smat \cinvec$. Differentiating the generalized force yields
\begin{equation}
    \kappa_{mm} =2\hbar\Re\!\left(\cinvec^\dagger\Smat^\dagger\mat K_m\partial_m\Smat\cinvec\right).
    \label{eq:trap_stiffness_response}
\end{equation}
Since $\FIrate_{mm}=4|\partial_m\Smat\cinvec|^2$, vanishing Fisher information implies $\partial_m\Smat\cinvec=0$ and thus $\kappa_{mm}=0$. Hence in free space a finite optical restoring force necessarily produces Fisher-information leakage. Moreover, since the net force vanishes at the equilibrium configuration
\begin{equation}
    \cinvec^\dagger\Smat^\dagger\partial_m\Smat\cinvec = i\cinvec^\dagger\GWS_m\cinvec=0,
\end{equation}
we find that $\partial_m\Smat\cinvec$ is orthogonal to $\Smat\cinvec$. Applying the Cauchy--Schwarz inequality to Eq.~\eqref{eq:trap_stiffness_response} therefore 
gives Eq.~\eqref{eq:free_trap_bound_single}. 

For translations in free space, the variance of each wavevector component is bounded by $k^2$, immediately recovering Eq.~\eqref{eq:stiffness_freespace}. The tighter bound in Eq.~\eqref{eq:free_trap_bound_single} additionally accounts for the momentum distribution of the outgoing field, as illustrated by the waveguide example in Fig.~\ref{fig:force_dec_balance}\textbf{c}. For the standing-wave $\mathrm{TM}_{11}$ mode, the outgoing field has vanishing mean axial momentum $\cinvec^\dagger\Smat^\dagger\mat K_m\Smat\cinvec = 0$ and an axial wavevector variance of $\cinvec^\dagger\Smat^\dagger\mat K_m^2\Smat\cinvec = \dot{N}_\text{in} k_z^2$. This accounts for the factor $k^2/k_z^2$ by which the Fisher-information leakage exceeds the lower bound in Eq.~\eqref{eq:stiffness_freespace}.

For translational trapping, we can also combine the directional bound into a coordinate-independent center-of-mass bound. Summing Eq.~\eqref{eq:free_trap_bound_single} over the three spatial directions and using $\sum_m\mat K_m^2=k^2$ for free-space propagating modes gives the free space trapping efficiency 
\begin{equation}
    \frac{\vert\sum_m \kappa_{mm} \vert^2}{\hbar^2 k^2 \dot{N}_{\rm in} \sum_m \FIrate_{mm}}
    \leq 1-\frac{\sum_m\left(\cinvec^\dagger \mat K_m\cinvec\right)^2}{\dot{N}_{\rm in}^2 k^2}
    \leq 1.
    \label{eq:free_trap_bound_com}
\end{equation}
Thus, irrespective of the choice of spatial coordinates, finite center-of-mass trapping in free space requires a finite  Fisher-information outflow. The bound in Eq.~\eqref{eq:free_trap_bound_com} additionally shows that a nonzero mean propagation momentum reduces the maximum attainable trapping efficiency. 

The free-space no-go theorem applies to optically confined degrees of freedom for the whole system, including rotational degrees of freedom subject to a restoring torque. It does not, however, exclude decoherence-free motion along unconfined coordinates, such as free rotations of an otherwise trapped particle. Since an unconfined rotation explores all angles, decoherence-free rotation requires that the scattered field be independent of the orientation about the rotation axis.

A simple realization is provided by an anisotropic Rayleigh particle aligned with a linearly polarized electric field along $\threevec e_z$, whose polarizability tensor is
\begin{equation}
    \pol^\text{eff} = \begin{pmatrix}
        a & 0 & 0\\
        0 & b & 0\\
        0 & 0 & c
    \end{pmatrix}.
\end{equation}
Even for $a\neq b$, rotations about $\threevec e_z$ leave the induced electric dipole and hence the scattered field unchanged, so that these rotations are decoherence free for all rotation angles when the confined coordinates are at their equilibrium, up to corrections of second order in the fluctuations of the confined coordinates. At the same time, the particle is optically confined against both transverse tilts if the conservative restoring torque dominates any destabilizing nonconservative torque contribution, i.e.,
\begin{equation}
    \Re(c-a) > \frac{k^3}{3\pi\epsilon_0}\Im(c^*a), \qquad
    \Re(c-b) > \frac{k^3}{3\pi\epsilon_0}\Im(c^*b).
\end{equation}
Note that the polarizability tensor $\pol^\text{eff}$ includes the radiative correction and is thus generally complex even for absorption-free particles. For $\Re\,c>0$, three-dimensional translational confinement can additionally be achieved using two counterpropagating, linearly polarized Gaussian beams.

It can be shown that for lossless, reciprocal Rayleigh particles with a nonzero local electric field, this alignment is necessary for decoherence-free full rotations unless the polarizability is rotationally symmetric about the rotation axis. Beyond the Rayleigh limit, the interface conditions impose additional geometric constraints.

\begin{figure*}
    \centering
    \includegraphics[width=1\linewidth]{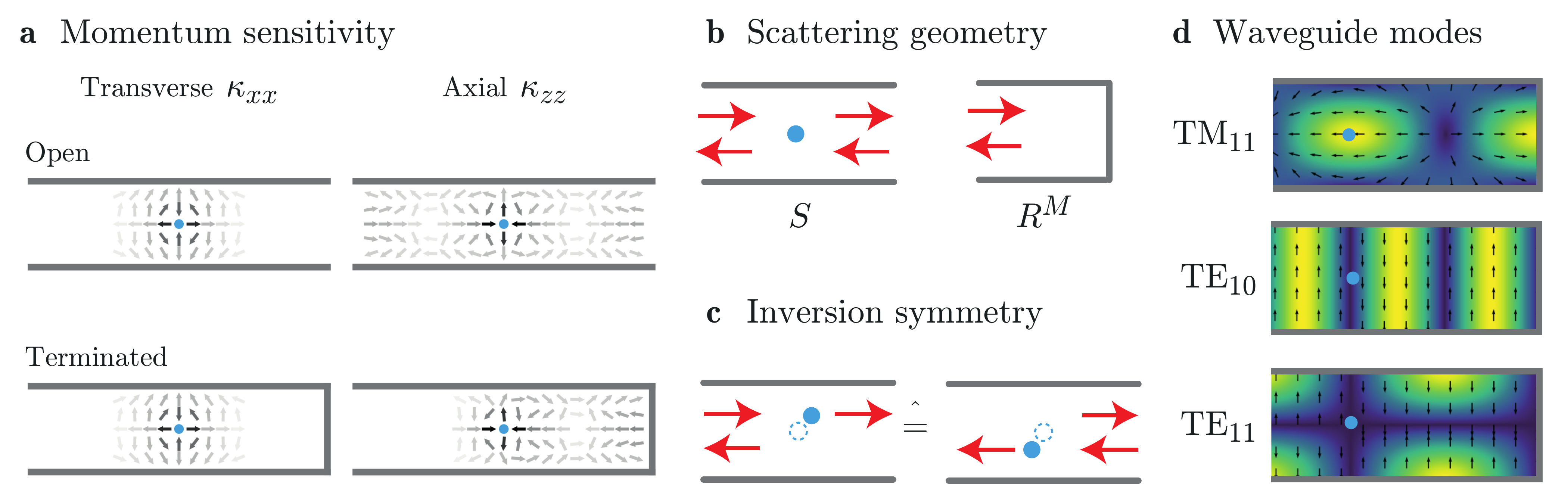}
    \caption{\textbf{Decoherence suppression through destructive interference.}
    A Rayleigh particle (blue circle, $r=15$ nm, $n=1.44$) is trapped at an antinode of a $\mathrm{TM}_{11}$ standing wave ($\lambda = 532$ nm) in a rectangular waveguide $L_x=L_y\approx 406$ nm terminated by a reflecting end plate.
     \textbf{a}~Momentum sensitivity in the open (top) and terminated (bottom) waveguide, i.e., $\threevec{v}_m = -\threevec{e}_m^\top \partial_m \mathrm{\sigma}_M$ of the Maxwell stress tensor $\mathrm{\sigma}_M$, whose flux through a surface $\partial V$ enclosing the particle determines the stiffness $\kappa_{mm}$ for transverse ($m=x,y$) and longitudinal ($m=z$) displacements. Arrows give direction, shading the magnitude ($|\threevec{v}_m|^2$ at log scale). For transverse displacements, the symmetry of the $\mathrm{TM}_{11}$ field about the waveguide axis confines the momentum sensitivity to the vicinity of the particle in both geometries. For axial displacements in the open waveguide, translational invariance along $z$ requires the momentum sensitivity to be carried by the propagating fields to the asymptotic region, such that a finite $\kappa_{zz}$ necessarily entails Fisher-information leakage. In the terminated waveguide, the end plate breaks this invariance and provides an additional channel for momentum transfer, redirecting the axial momentum sensitivity away from the outgoing field. Consequently, translational Fisher-information leakage is suppressed despite finite trapping stiffness.
    \textbf{b}~Decomposition of the terminated waveguide into the local scattering system $\mathrm{S}$, formed by the particle inside the open waveguide, and the reflection matrix $\mathrm{R}^M$ of the end plate.
    \textbf{c}~Inversion symmetry of the local scattering system. A displacement $\delta q$ from the symmetry center is equivalent to the displacement $-\delta q$ with left- and right-side channels interchanged.
    \textbf{d} Electric-field profiles of the propagating waveguide modes ($\mathrm{TE}_{01}$ is equivalent to $\mathrm{TE}_{10}$ by x-y symmetry and is not shown). At the antinode of the incident $\mathrm{TM}_{11}$ standing wave, the induced dipole is longitudinally polarized and remains so to first order in the particle displacement. The first-order scattering response is thus confined to the phase-matched $\mathrm{TM}_{11}$ mode, while the transversely polarized TE modes remain uncoupled. 
    }
    \label{fig:decoh_suppression}
\end{figure*}

\section{Decoherence suppression for trapped particles}
\label{sec:no_go_supp}

The free-space no-go theorem, Eq.~\eqref{eq:stiffness_freespace}, relies on the information about the mechanical coordinate encoded in the momentum of the outgoing field. This result can be circumvented in the presence of a fixed scattering element, which provides an additional channel for momentum transfer. The force on the movable object may then retain a coordinate dependence while the first-order scattering responses destructively interfere in the outgoing fields. This mechanism underlies the suppression of recoil heating with hemispherical mirrors \cite{gajewski2025backaction} (see also Ref.~\cite{weiser2025backaction}).
Here, we exploit the same principle in a waveguide geometry.

We consider a Rayleigh particle trapped inside a terminated rectangular waveguide [Fig.~\ref{fig:decoh_suppression}, see also Fig.~\ref{fig:force_dec_balance}\textbf{c}]. The waveguide dimensions are chosen such that the only propagating modes are $\mathrm{TE}_{10}$, $\mathrm{TE}_{01}$, $\mathrm{TE}_{11}$, and $\mathrm{TM}_{11}$. The incident $\mathrm{TM}_{11}$ mode forms a standing wave in which the particle is trapped at an electric-field antinode. At this position, the electric field is longitudinally polarized and the orientational trap aligns the particle such that $\pol^\text{eff}\threevec e_z \propto \threevec e_z$.

To identify which elements of this geometry are required, we first ask where the momentum transferred to the particle is taken up. We refer to the displacement derivative $-\partial_m \mathrm{\sigma}_M$ of the Maxwell stress tensor as the momentum sensitivity [Fig.~\ref{fig:decoh_suppression}\textbf{a}]. Its flux through the boundary $\partial V$ of a volume $V$ enclosing only the particle determines the stiffness 
\begin{equation}
    \kappa_{mm} = \int_{\partial V} (- \partial_m \mathrm{\sigma}_M \threevec{e}_m )\cdot \threevec{n}  d \sigma,
\end{equation}
whereas its flux through a surface in the far field gives the displacement sensitivity of the momentum carried by the outgoing field. In free space, no other object can take up this momentum. A finite stiffness therefore necessarily implies that the outgoing field encodes the displacement. A fixed scattering element that breaks translational invariance along $m$ instead provides an additional channel for this momentum. In the waveguide, the side walls break translational invariance in the transverse directions and take up the transverse momentum sensitivity, such that a finite transverse stiffness is compatible with vanishing transverse Fisher-information leakage already in the open waveguide. Along the waveguide axis, by contrast, the open waveguide remains translationally invariant, the axial momentum sensitivity propagates along the guide, and a finite $\kappa_{zz}$ entails Fisher-information leakage. The end plate breaks this remaining invariance and redirects the axial momentum sensitivity to the reflector.

Breaking translational invariance makes the suppression possible but does not explain it for the waveguide geometry. Whether the leakage vanishes is decided by the interference of the direct and end-reflected fields. To analyze this interference, we decompose the geometry into the particle inside an open waveguide and the reflecting end plate [Fig.~\ref{fig:decoh_suppression}\textbf{b}]. The local scattering system is inversion symmetric about the equilibrium position of the particle [Fig.~\ref{fig:decoh_suppression}\textbf{c}]. A displacement $\delta \confvec{q}$ from the symmetry center is thus equivalent to the displacement $-\delta \confvec{q}$ with left- and right-side channels interchanged, such that the first-order scattering responses in inversion-related channels acquire opposite signs. A suitably phase- and mode-matched reflector can therefore cancel these responses in the outgoing field without eliminating the local trapping force, while unmatched channels can still lead to Fisher-information leakage. In the single-scattering approximation and neglecting evanescent modes, inversion symmetry of the local scattering system gives the externally visible sensitivity
\begin{equation}
    \partial_m\mat S^\text{eff}\cinvec
    =(\mat R^M-\mat 1)(\partial_m\mat T^{RL}+\partial_m\mat R^R)\cinvec,
\end{equation}
where the matrix $\mat R^M$ describes reflection from the end plate and $\mat T^{RL}$ and $\mat R^R$ describe transmission and reflection by the particle and $\mat S^\text{eff}$ the effective scattering matrix of the full system. Here, we have used that the end plate is phase matched on the incident $\mathrm{TM}_{11}$ mode, such that $\mat R^M\cinvec=\cinvec$.

At the trap center, the incident standing-wave field is stationary to first order in the particle displacement. Neglecting the position dependence of the effective polarizability, the induced dipole therefore remains longitudinal to first order. Since the TE modes have no longitudinal electric-field component [Fig.~\ref{fig:decoh_suppression}\textbf{d}] and $\mathrm{TM}_{11}$ is the only propagating TM mode, the first-order scattering response is confined to the phase-matched $\mathrm{TM}_{11}$ channel. Consequently,
\begin{equation}
    \partial_m\mat S^\text{eff}\cinvec=0.
\end{equation}
The first-order translational Fisher-information leakage thus vanishes despite finite translational trapping stiffness. Moreover, free rotations about the waveguide axis are decoherence free by the mechanism discussed in Sec.~\ref{sec:no_go}.

\section{Decoherence reduction by wavefront shaping and system design}
\label{sec:decoh_supp}

The bound in Eq.~\eqref{eq:singleparticletradeoff} constrains the generalized forces and associated decoherence at a fixed incident photon flux.
In many experiments, however, the objective is instead to generate a prescribed force $F^b$ while minimizing decoherence, allowing the incident photon flux to vary between incident wavefronts. This raises the question of how far decoherence can be suppressed by adapting the incident wavefront or the scattering system.

Since the Fisher-information rate determines local decoherence, we consider an optimization problem in which it serves as the cost function and the prescribed force as a constraint. To quantify the performance of different scattering configurations, we introduce the force-to-decoherence ratio
\begin{equation}
    r^{\text{F}}(\cinvec) = \frac{4(F^b)^2}{\hbar^2\FIrate(\cinvec)},
\end{equation}
whose maximization at fixed force is equivalent to minimizing the Fisher-information cost. In terms of the momentum transfer and Fisher information per incident photon, this ratio can be expressed as
\begin{equation}
    r^{\text{F}}=\dot{N}_{\text{in}}\eta^{\text{F}}, \qquad
    \eta^{\text{F}}=\frac{4(F/\dot{N}_\text{in})^2}{\hbar^2(\FIrate/\dot{N}_\text{in})}\leq1,
\end{equation}
where $\eta^{\text{F}}$ quantifies the per coherent photon efficiency of generating a force and is bounded by unity according to Eq.~\eqref{eq:singleparticletradeoff}. This decomposition reveals two routes towards increasing the force-to-decoherence ratio: improving the per-photon efficiency or increasing the photon flux while maintaining the prescribed force.

For a fixed incident photon flux, we have already seen that GWS eigenstates with nonzero eigenvalues saturate the per-photon efficiency bound (Fig.~\ref{fig:force_dec_balance}\textbf{a}). For such states, the force-to-decoherence ratio is therefore determined solely by the photon flux required to generate the prescribed force,
\begin{equation}
    r^{\text{F}}=\dot{N}_{\text{in}}=\frac{|F^b|}{\hbar|\lambda|},
\end{equation}
where $\lambda$ is the corresponding GWS eigenvalue, with its sign matching that of the target force. Consequently, among the GWS eigenstates, those with the weakest mechanical response minimize decoherence at fixed force. This is illustrated in Fig.~\ref{fig:force_dec_balance}\textbf{a}(ii), where the incident field exerts only a weak attractive force on the particle. This selection of weakly interacting states to suppress decoherence is the \emph{weak-coupling strategy} introduced in Sec.~\ref{sec:mainresults}.
In practice, the selection of weakly interacting states is also limited by the numerical or experimental accuracy with which the scattering-matrix derivatives can be determined.

\subsection{Wavefront shaping}
We now apply the weak-coupling strategy to optical trapping in free space. Rather than prescribing a force, we seek to achieve an overall trapping stiffness $\Tr(\kappa)=\kappa^{b}$ while minimizing recoil heating given by the local decoherence, as quantified by the Fisher-information rate $\Tr(\FIrate)$. Analogously to the force optimization, we introduce the trapping-to-decoherence ratio
\begin{equation}
\label{eq:trapping_to_decoherence}
    r^\text{trap} = \frac{(\kappa^{b})^2}{(\hbar k)^2\Tr(\FIrate)}  = \dot{N}_{\text{in}}\eta^\text{trap},
\end{equation}
where the per-photon trapping efficiency
\begin{equation}
    \eta^\text{trap} = \frac{[\Tr(\kappa/\dot{N}_\text{in})]^2}{(\hbar k)^2\Tr(\FIrate/\dot{N}_\text{in})}\leq 1
\end{equation}
is bounded by unity according to the free-space trapping--decoherence tradeoff Eq.~\eqref{eq:stiffness_freespace}. The photon flux required to achieve the prescribed trapping stiffness is
\begin{equation}
    \dot{N}_{\text{in}}=\frac{\kappa^{b}}{\Tr(\kappa/\dot{N}_\text{in})}.
\end{equation}
As in the force optimization, weak coupling can therefore enhance the trapping-to-decoherence ratio by reducing the mechanical response per photon while maintaining a sufficiently high per-photon efficiency.

\begin{figure*}[t!]
    \centering
    \includegraphics[width=\linewidth]{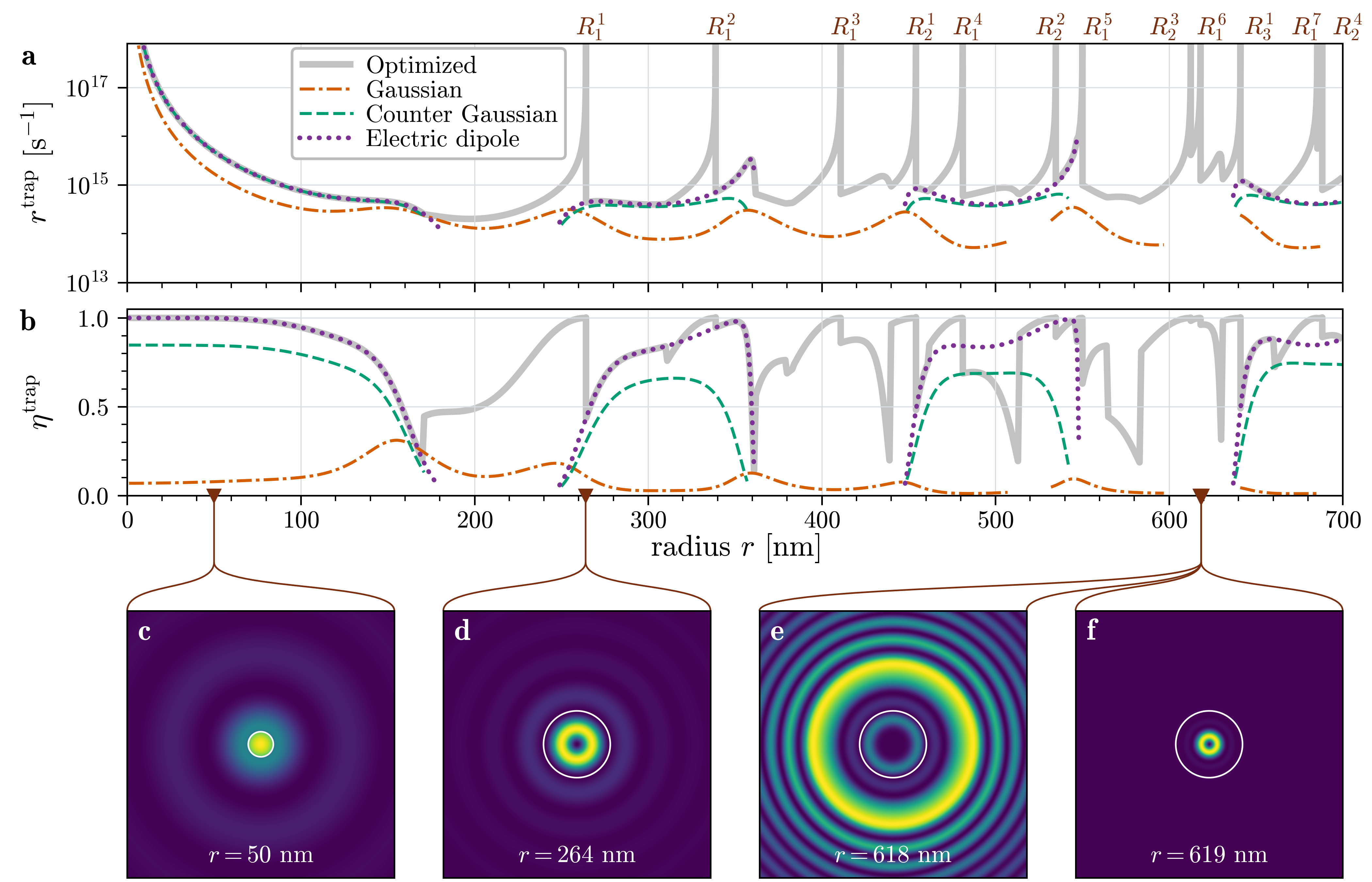}
    \caption{\textbf{Optimal trapping of a Mie sphere.}
    The incident field ($\lambda = 532$ nm) is optimized to minimize recoil heating of a Mie sphere ($n=1.44$) at a prescribed overall trapping stiffness $\kappa^b = 10^{-5}$ N/m.
    \textbf{a} Trapping-to-decoherence ratio $r^\mathrm{trap}$ as a function of the sphere radius for the optimized field (gray), a single Gaussian beam (orange, dashed-dotted, NA$=1$), counterpropagating Gaussian beams (green, dashed, NA$=1$), and a dipole field (purple, dotted). The curves are shown only for radii at which the respective fields provide stable confinement. The optimized ratio diverges as the radius approaches $R_i^\ell$ from below where the electric field of a TE multipole of order $\ell$ vanishes at the particle boundary, satisfying $j_\ell(knR_i^\ell)=0$.
    \textbf{b} Trapping efficiency $\eta^\mathrm{trap}$ of the optimized fields, approaching unity as $r \to R_i^\ell$ from below.
    \textbf{c}--\textbf{f} Electric field intensity distributions of the optimized trapping fields for sphere radii $r=50$, $264$, $618$, and $619\,\mathrm{nm}$, respectively.  The white circles indicate the particle boundary. The distinct field distributions in \textbf{e} and \textbf{f} illustrate the transition between different multipole orders as the particle radius crosses a nodal radius. Within the $(2\ell+1)$-fold degenerate optimal eigenspace, we choose the state with azimuthal index $m=0$ about the $z$ axis.
}
    \label{fig:Mie:trapping_ratio}
\end{figure*}

We now investigate to what extent wavefront shaping can exploit this mechanism by maximizing $r^\text{trap}$ subject to the trapping constraints
\begin{equation}
\label{eq:trapping_constraints}
    \kappa \succ 0, \qquad \lvert F\rvert = 0.
\end{equation}
We refer to the resulting optimized fields as \emph{decoherence-optimal trapping states}.

Temporarily relaxing the trapping constraints, the maximization of $r^\text{trap}$ reduces to the maximization of a generalized Rayleigh quotient, which can be solved via the generalized eigenvalue problem
\begin{equation}
    -\sum_m \partial_m\GWS_m\,\cinvec = \lambda \sum_m \FImat_{mm}\cinvec.
\end{equation}
In general, the resulting eigenstates must be checked against the trapping constraints. In the examples considered below, the eigenstate corresponding to the largest eigenvalue $\lambda$ already satisfies these constraints and thus realizes the global optimum of the optimization problem.

We now apply this to a homogeneous dielectric sphere. Owing to rotational and inversion symmetry, both operators entering the generalized eigenvalue problem are diagonal in the vector-spherical-wave basis. 
The optimization thus reduces to comparing multipole sectors $(s,\ell)$ with polarization $s\in\{\mathrm{TE},\mathrm{TM}\}$ and multipole order $\ell$, each forming a $(2\ell+1)$-fold degenerate eigenspace whose states all yield the same trapping-to-decoherence ratio. Because each sector has definite parity, its fields exert no net force on a sphere at the origin, so that only the positivity of the stiffness in Eq.~\eqref{eq:trapping_constraints} remains to be checked.

Figure~\ref{fig:Mie:trapping_ratio}\textbf{a} shows the optimized trapping-to-decoherence ratio $r^\text{trap}$ as a function of the sphere radius $r$. For comparison, we also show the results for a dipole field (purple), two counterpropagating Gaussian beams (green), and a single Gaussian beam (orange). Each curve is shown only in the parameter regime in which the corresponding field provides stable confinement. 

In the small-particle regime, the optimized fields offer little improvement over conventional trapping fields, where electric dipole and counterpropagating Gaussian fields are optimal. For larger particles, however, wavefront shaping offers a substantial advantage. Around $r=170\,\mathrm{nm}$, the dipole and counterpropagating Gaussian fields lose stability, whereas stable confinement remains possible by switching to a different multipole sector.

More strikingly, besides the divergence for vanishing particle size, which reflects the weak-coupling scaling of Rayleigh particles (cf.~Sec.~\ref{sec:decoh_supp:coupling}), the optimized trapping-to-decoherence ratio exhibits a series of divergences, the first occurring near $r=264\,\mathrm{nm}$ [Fig.~\ref{fig:Mie:trapping_ratio}\textbf{d}] for a magnetic dipole trapping field. These divergences originate from electromagnetic fields with vanishing electric field at the particle boundary. How closely such fields can be approached in practice is set by the numerical or experimental noise level.

The locations of these divergences can be predicted analytically. For a magnetic multipole of order $\ell$, the radial dependence of the internal electric field is given by the spherical Bessel function $j_\ell(knr)$, where $n$ is the relative refractive index of the sphere. The electric field therefore vanishes at the particle boundary for sphere radii $R_i^\ell$ satisfying
\begin{equation}
    j_\ell(knR_i^\ell)=0,
\end{equation}
where the subindex $i$ indicates that $R_i^\ell$ is the $i$th node of the spherical Bessel function.

The physical origin of these divergences can be understood by noting that a small displacement of the particle changes the permittivity distribution only in the immediate vicinity of its boundary (i.e. Fisher information sources are solely located at the boundary \cite{huepfl2024continuity,weimar2026controlling}). As the electric field at the boundary approaches zero, the scattered field thus becomes increasingly insensitive to particle displacements, suppressing the Fisher-information leakage. At the same time, the electric field inside the particle can remain substantial [see Fig.~\ref{fig:Mie:trapping_ratio}\textbf{d}]. It is therefore not the scattering itself that becomes weak, but rather the coupling between the optical field and the mechanical degree of freedom.

The stability of the trap can also be understood physically. For $r$ slightly below $R_i^\ell$, the field intensity decreases radially toward the node, producing a restoring force. On crossing $R_i^\ell$, the radial intensity gradient points outward and the same mode becomes antitrapping. This explains the asymmetric shape of the divergences and the successive switching between different multipoles. For example, between $r=618\,\mathrm{nm}$ and $619\,\mathrm{nm}$, the optimization switches from a magnetic multipole of order $\ell=6$ to an electric multipole of order $\ell=2$ as the former becomes unstable [Fig.~\ref{fig:Mie:trapping_ratio}\textbf{e,f}].

Finally, Fig.~\ref{fig:Mie:trapping_ratio}\textbf{b} shows the per-photon trapping efficiency $\eta^\text{trap}$. However, a high efficiency alone does not guarantee low decoherence at fixed stiffness. Around $r=500\,\mathrm{nm}$, for instance, the optimized field is less efficient than the dipole field, but achieves a larger $r^\text{trap}$ because it couples more weakly and is used at a higher photon flux. Conversely, for small particles, counterpropagating Gaussian beams are less efficient than the dipole field, but reach almost the same $r^\text{trap}$: part of their photons occupy multipoles that barely interact with the particle and thus contribute neither to trapping nor to decoherence. The efficiency therefore measures how well the incident photons are used, whereas $r^\text{trap}$ measures the decoherence at a given stiffness.

Near the nodal radii, both quantities are large. With $\Delta R = R^\ell_i-r$, the stiffness per photon decreases as $\Delta R$ and the Fisher information per photon as $\Delta R^2$, so that the efficiency approaches unity while $r^\text{trap}$ diverges as $1/\Delta R$. The optimized fields thus realize the weak-coupling strategy introduced above. In practice, the enhancement is limited by residual absorption, by the required photon flux, which grows as $1/\Delta R$, and by the shrinking harmonic range of the trap $\propto \sqrt{\Delta R}$.

These results highlight wavefront shaping as a useful tool for enhancing optical trapping by adapting the incident field to the particle \cite{taylor2015enhanced,butaite2024photon,kleine2025wavefront,marot2026recoil}.

\subsection{System design}
\label{sec:decoh_supp:coupling}

Rather than selecting weakly interacting incident states of a given scattering system, we can also implement the weak-coupling strategy by designing the scattering system itself. Specifically, we seek to suppress the derivative of the scattering matrix with respect to the mechanical configuration, $\|\partial_m\Smat^\mathrm{tot}\|=\mathcal{O}(\epsilon)$ for a small parameter $\epsilon>0$, and compensate for the resulting reduction in optical force per incident photon by increasing the incident photon flux.

\begin{figure}
    \centering
    \includegraphics[width=\linewidth]{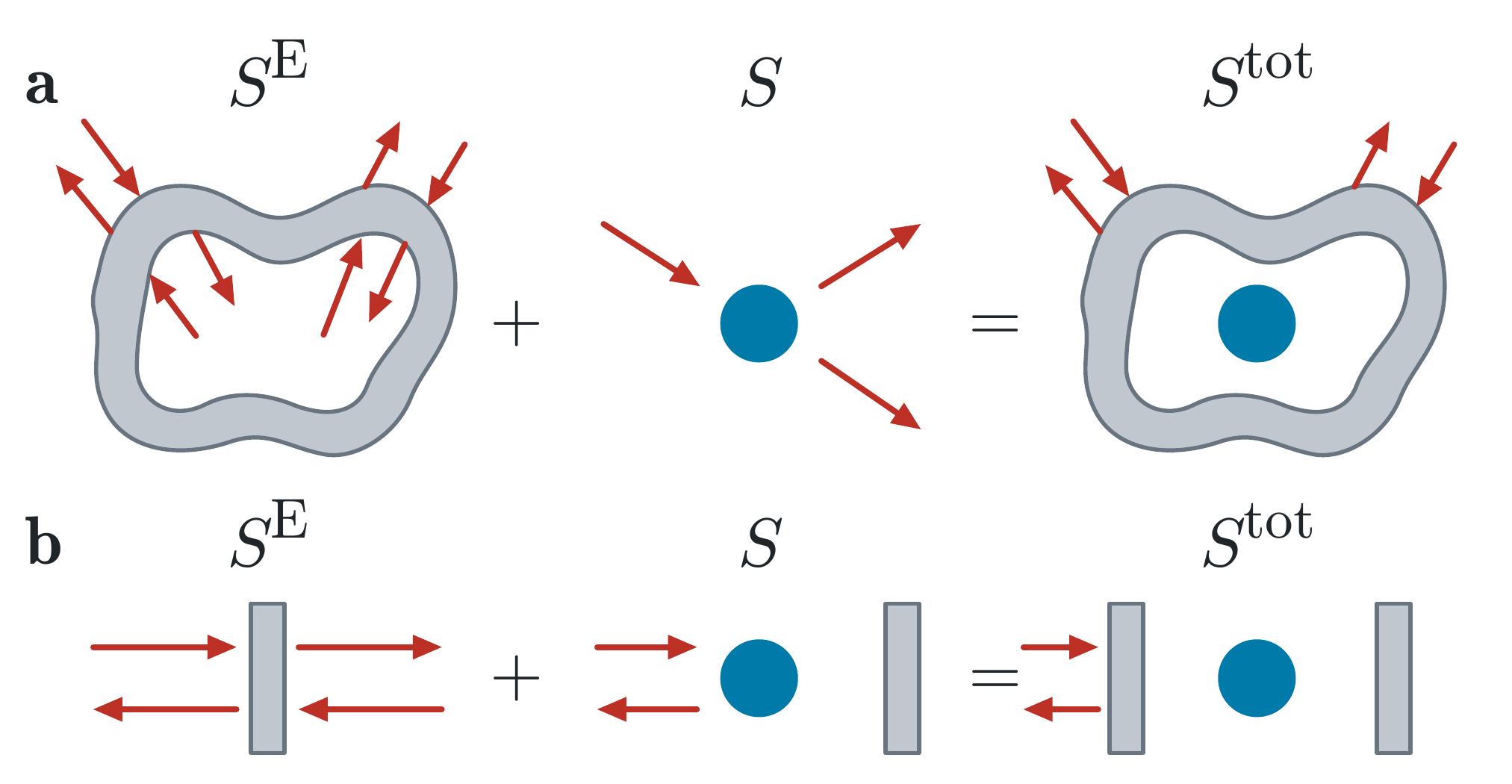}
    \caption{\textbf{Decoherence suppression through weak optical coupling.}
    \textbf{a} Decomposition of the total scattering system $\Smat^\mathrm{tot}$ into a local scattering system $\Smat$ and its scattering environment $\Smat^E$. Weak transmission through the environment suppresses the sensitivity of the outgoing radiation to the mechanical configuration without reducing the local light--matter interaction.
    \textbf{b} Implementation in a single-sided optical cavity, where the particle and the perfectly reflecting back mirror constitute the local scattering system, while the partially transmitting mirror controls the coupling to the environment. Away from resonance, reducing the mirror transmission while increasing the incident photon flux maintains the intracavity field and optical force while suppressing Fisher-information leakage.
    }
    \label{fig:decoh_suppression:assymptotic}
\end{figure}

One way to realize this is to weakly couple the mechanical scattering system to the external electromagnetic field, as illustrated in Fig.~\ref{fig:decoh_suppression:assymptotic}\textbf{a}. In this case, radiation must first be transmitted through the scattering environment to interact with the mechanical objects, and the resulting configuration-dependent scattering response must be transmitted back to the exterior. Denoting the corresponding transmission matrices by $\mat{T}^-$ and $\mat{T}^+$, respectively, the scattering response $\partial_m\Smat$ translates into an externally visible sensitivity
\begin{equation}
    \partial_m\Smat^\mathrm{tot} = \mat{T}^+\mat{M}^-\partial_m\Smat\mat{M}^+\mat{T}^-,
\end{equation}
where $\mat{M}^- = \left(\mat{1}-\Smat(\confvec q)\mat{R}^+\right)^{-1}$ and $\mat{M}^+ = \left(\mat{1}-\mat{R}^+\Smat(\confvec q)\right)^{-1}$ account for multiple scattering between the system and its scattering environment, with $\mat{R}^+$ denoting the reflection matrix of the environment for radiation incident from within. Physically, light must couple into the system to interact with the mechanical degree of freedom and subsequently couple out to carry information about it. Reducing both transmission matrices to $\mathcal{O}(\sqrt{\epsilon})$ therefore suppresses the externally visible sensitivity to $\mathcal{O}(\epsilon)$, provided that $\partial_m\Smat$ and the multiple-scattering factors $\mat{M}^\pm$ remain bounded as $\epsilon\rightarrow0$.

A simple realization of this mechanism is a single-sided, single-mode lossless optical cavity containing a scattering object at position $x$, as illustrated in Fig.~\ref{fig:decoh_suppression:assymptotic}\textbf{b}. For a lossless cavity with external coupling rate $\kappa^\mathrm{ex}$ and position-dependent detuning $\Delta(x)=\omega-\omega_\mathrm{cav}(x)$ from the resonance frequency $\omega_\mathrm{cav}(x)$ of the cavity mode, the GWS and Fisher-information operators are given by 
\begin{equation}
    \GWS_x = \frac{\kappa^\mathrm{ex}\partial_x\Delta(x)}
    {(\kappa^\mathrm{ex}/2)^2+\Delta^2(x)},\qquad
    \FImat_{xx}=4\GWS_x^2.
\end{equation}
For fixed nonzero $\Delta(x)$ and $\partial_x\Delta(x)$, reducing the external coupling rate while maintaining the prescribed force requires an incident photon flux $\dot N_\mathrm{in}\propto(\kappa^\mathrm{ex})^{-1}$ and suppresses the Fisher-information rate as $\FIrate_{xx}\propto\kappa^\mathrm{ex}$. Physically, the intracavity field generating the optical force is maintained while its coupling to the scattering environment is reduced. This suppression is limited by the sudden approximation: the cavity response time, set by the field ring-down time ${\sim}(\kappa^\mathrm{ex})^{-1}$, grows as the external coupling is reduced, so the scaling holds only while this time remains short compared to the envelope and mechanical timescales. In contrast, close to resonance, resonant enhancement through multiple scattering can compensate for the reduced external coupling and thereby prevent decoherence suppression. Scattering into free-space modes outside the cavity, neglected in this single-mode model, adds recoil heating~\cite{gonzalezballestero2019theory}, whose rate is itself modified by the Purcell effect~\cite{lednev2026engineering}.

Alternatively, the weak-coupling strategy can be implemented by reducing the local light--matter interaction itself. For instance, reducing the radius $r$ of a Rayleigh particle yields a force-to-decoherence ratio scaling as $r^\mathrm{F}\propto r^{-3}$, since in this limit the gradient force ($\propto r^3$) dominates over the scattering force ($\propto r^6$).
The same principle underlies far-detuned optical trapping, where reduced light--matter coupling is compensated by a larger optical intensity \cite{grimm2000optical}.

\section{Conclusion}
\label{sec:conclusion}

In summary, we showed that the quantum master equation of an arbitrary mechanical system under lossless electromagnetic scattering in the sudden (quasistatic) approximation is fully determined by the classical $\Smat$-matrix. The resulting decoherence rate is thus set by the discrimination rate~\cite{PhysRevLett.127.253902} and the optical forces by the generalized Wigner--Smith matrix~\cite{PhysRevLett.119.033903,horodynski2020optimal}. Both are built from the $\Smat$-matrix and its configuration dependence, and are therefore directly accessible to interferometric measurements and wavefront shaping. In the limit of localized states, the quantum dynamics are fully characterized in terms of the optical forces and their first derivatives together with the Fisher-information matrix. Since we made no assumption about the specifics of the mechanical system, these results hold for particles of arbitrary size and shape, and even for systems with multiple particles. This generality allows us to draw several generic and rigorous conclusions about the relation between decoherence and optical manipulation in nanoscale quantum systems: This connection yields a fundamental force--decoherence tradeoff, showing that for coherent light optical forces inevitably incur a decoherence cost and identifying decoherence-optimal input states directly from the scattering matrix and its configuration derivatives. For optical trapping in free space, momentum conservation adds a no-go theorem for coherent illumination in free space: a restoring force requires a first-order change of the outgoing light and hence information leakage. A fixed structure that absorbs the momentum transfer lifts this restriction, leaving only a residual decoherence bound, thereby enabling strongly decoherence-suppressed trapping. The connection between momentum and information flow can further be used to optimize tasks of micromanipulation on quantum mechanical objects. As an example, we demonstrated how wavefront shaping of the trapping light can steer the information about the center-of-mass position of a Mie sphere towards the detector.

Natural extensions of our work include absorbing scatterers, retarded interactions beyond the sudden approximation such as cavity-mediated dynamical backaction, wavefront shaping for the simultaneous detection of several coordinates, and the experimental implementation of decoherence-optimal light fields by wavefront shaping in levitated optomechanics. More broadly, our results establish the $\Smat$-matrix framework as a natural language for decoherence-limited optomechanics and provide a systematic route to designing optical control protocols under explicit decoherence budgets.

\section*{Acknowledgments}
We thank Carlos Gonzalez-Ballestero, Klaus Hornberger, and Zeyu Kuang for fruitful discussions. B.A.S. acknowledges funding by the Carl-Zeiss-Foundation through the Carl-Zeiss-Foundation Center QPhoton. B.A.S.~is supported by the DFG No.~510794108. This research was funded in part by the Austrian Science Fund (FWF) [10.55776/PIN7240924].

\medskip
\noindent\textit{Note added.}---During the completion of this manuscript, we became aware of related work by Clemens Jakubec and Kanu Sinha.

\bibliography{references_arxiv}

\end{document}